\documentclass[journal]{IEEEtran}

\usepackage{cite}
\usepackage{amsmath,amssymb}
\usepackage{graphicx}
\usepackage{xcolor}
\usepackage{tikz}
\usetikzlibrary{arrows.meta,positioning,calc,fit,shadows,decorations.pathreplacing}
\usepackage{booktabs}
\usepackage{multirow}
\usepackage{array}
\usepackage[hyphens]{url}

\newtheorem{proposition}{Proposition}

\begin{document}

\title{Beyond Upscaler Awareness: An Effective-Filter Analysis of Codec-Aware Downscaling}

\author{Esteban~Pesnel,~\IEEEmembership{Student Member,~IEEE,}
        Julien~Le~Tanou,~\IEEEmembership{Member,~IEEE,}
        Micha\"el~Ropert,
        Thomas~Maugey,~\IEEEmembership{Member,~IEEE,}
        and~Aline~Roumy,~\IEEEmembership{Member,~IEEE}%
\thanks{Manuscript received XXX; revised XXX.}%
\thanks{E. Pesnel is with MediaKind, Rennes, France, and with Inria, Rennes,
France (e-mail: esteban.pesnel@inria.fr).}%
\thanks{J. Le Tanou and M. Ropert are with MediaKind, Rennes, France.}%
\thanks{T. Maugey and A. Roumy are with Inria, Univ Rennes, CNRS, IRISA,
Rennes, France.}}

\markboth{IEEE Transactions on Image Processing}%
{Pesnel \MakeLowercase{\textit{et al.}}: Beyond Upscaler Awareness: An Effective-Filter Analysis of Codec-Aware Downscaling}

\maketitle

\begin{abstract}
Adaptive bitrate (ABR) streaming downscales each video before encoding, usually
with fixed filters that ignore the client upscaler and the codec. We ask what a
learned downscaler learns when the codec is in its training loop. Without
compression, we prove that the pseudoinverse of a fixed linear upscaler
minimizes the mean squared error among all downscalers, linear or not. Training
bias-free networks makes each output pixel an exact linear filter of the input,
read from the network Jacobian. Without a codec, the network converges to a
nearly fixed filter whose mean lies within 0.3\% of the pseudoinverse. Trained
through the real encoder with an analytic surrogate gradient, it becomes
content-adaptive: its cutoff frequency drops as the quantization parameter
increases, more with x264 than with VVenC, and more in flat regions than on
edges and textures. A single principal direction, aligned with the cutoff,
carries at least 69\% of the filter variance, so the learned operator is close
to a one-parameter family of filters. With x264, x265, and VVenC and five
quality metrics, codec-aware training saves up to 5.2\% PSNR bitrate over
bicubic, while the training-free pseudoinverse remains best for LPIPS.
\end{abstract}


\IEEEpeerreviewmaketitle

\section{Introduction}
\label{sec:intro}

\begin{figure*}[t]
  \centering
  \definecolor{lrn}{HTML}{D9534F}%
  \definecolor{lrnD}{HTML}{A93226}%
  \definecolor{cdc}{HTML}{2E86AB}%
  \definecolor{gx}{HTML}{5D6D7E}%
  \definecolor{srv}{HTML}{EEF4FA}%
  \definecolor{srvD}{HTML}{9FB9D3}%
  \definecolor{cli}{HTML}{FBF5EE}%
  \definecolor{cliD}{HTML}{DCC7AE}%
  \definecolor{ink}{HTML}{2B2B2B}%
  \definecolor{fwd}{HTML}{3D4A5C}%
  \begin{tikzpicture}[
      font=\footnotesize, text=ink,
      >={Stealth[length=4.2pt,width=3.6pt]},
      fw/.style={->, line width=0.75pt, draw=fwd},
      blk/.style={draw=#1, fill=#1!10, line width=0.7pt, rounded corners=2.5pt,
        minimum height=0.74cm, minimum width=1.3cm, align=center, inner sep=2pt,
        drop shadow={opacity=0.14, shadow xshift=0.7pt, shadow yshift=-0.7pt}},
      ttl/.style={font=\footnotesize\bfseries, anchor=north west, inner sep=0pt},
      lab/.style={font=\footnotesize, inner sep=1pt},
    ]
    \newcommand{\slab}[5]{%
      \filldraw[lrnD, line width=0.4pt, fill=lrn!#4] (#1,#5-#3/2) rectangle ++(#2,#3);
      \filldraw[lrnD, line width=0.4pt, fill=lrn!#4!white!70!lrn] (#1,#5+#3/2) -- ++(0.07,0.07) -- ++(#2,0) -- ++(-0.07,-0.07) -- cycle;
      \filldraw[lrnD, line width=0.4pt, fill=lrn!#4!black!8] (#1+#2,#5-#3/2) -- ++(0.07,0.07) -- ++(0,#3) -- ++(-0.07,-0.07) -- cycle;}
    \fill[srv, rounded corners=5pt] (0,-1.8) rectangle (8.3,1.8);
    \draw[srvD, line width=0.5pt, rounded corners=5pt] (0,-1.8) rectangle (8.3,1.8);
    \node[ttl, text=srvD!60!black] at (0.14,1.68) {Server};
    \fill[cli, rounded corners=5pt] (10.9,-1.05) rectangle (18.05,1.05);
    \draw[cliD, line width=0.5pt, rounded corners=5pt] (10.9,-1.05) rectangle (18.05,1.05);
    \node[ttl, text=cliD!55!black] at (11.04,0.93) {Client};
    \begin{scope}
      \clip[rounded corners=2pt] (0.150,-0.562) rectangle (2.150,0.562);
      \node[inner sep=0pt] at (1.150,0.000) {\includegraphics[width=2.000cm]{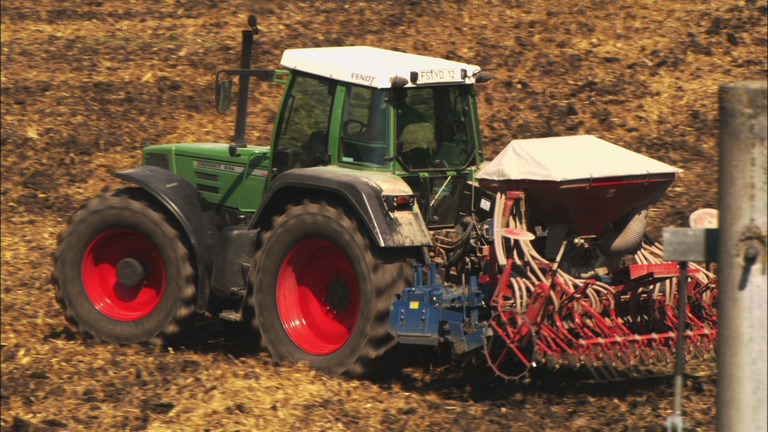}};
    \end{scope}
    \draw[black!30, line width=0.4pt, rounded corners=2pt] (0.150,-0.562) rectangle (2.150,0.562);
    \node[lab] at (1.15,-0.78) {$\boldsymbol{x}$};
    \draw[fw] (2.20,0) .. controls (2.58,0) and (2.48,1.17) .. (2.80,1.17);
    \slab{2.85}{0.13}{0.620}{32}{1.17}
    \slab{3.17}{0.13}{0.570}{46}{1.17}
    \slab{3.49}{0.13}{0.520}{60}{1.17}
    \slab{3.81}{0.13}{0.558}{74}{1.17}
    \begin{scope}
      \clip[rounded corners=1.5pt] (5.500,0.776) rectangle (6.900,1.564);
      \node[inner sep=0pt] at (6.200,1.170) {\includegraphics[width=1.400cm]{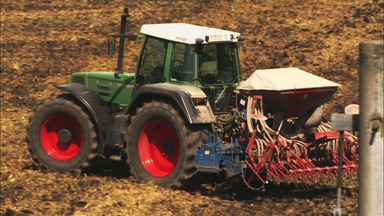}};
    \end{scope}
    \draw[black!30, line width=0.4pt, rounded corners=1.5pt] (5.500,0.776) rectangle (6.900,1.564);
    \draw[fw] (4.06,1.17) -- (5.450,1.17) node[midway, above=0.5pt, lab, text=lrnD] {$\downarrow 3/2$};
    \draw[fw] (6.93,1.17) -- (7.13,1.17);
    \shade[left color=cdc!72, right color=cdc!100!black, draw=cdc!70!black, line width=0.45pt, rounded corners=1pt] (7.15,0.92) -- (7.15,1.42) -- (8.05,1.31) -- (8.05,1.03) -- cycle;
    \draw[black!22, line width=0.35pt, fill=black!30] (8.080,1.085) rectangle ++(0.17,0.17);
    \draw[black!22, line width=0.35pt, fill=white] (8.250,1.085) rectangle ++(0.17,0.17);
    \draw[black!22, line width=0.35pt, fill=black!30] (8.420,1.085) rectangle ++(0.17,0.17);
    \draw[black!22, line width=0.35pt, fill=black!30] (8.590,1.085) rectangle ++(0.17,0.17);
    \draw[black!22, line width=0.35pt, fill=white] (8.760,1.085) rectangle ++(0.17,0.17);
    \draw[black!22, line width=0.35pt, fill=white] (8.930,1.085) rectangle ++(0.17,0.17);
    \draw[black!22, line width=0.35pt, fill=black!30] (9.100,1.085) rectangle ++(0.17,0.17);
    \draw[black!22, line width=0.35pt, fill=white] (9.270,1.085) rectangle ++(0.17,0.17);
    \draw[black!22, line width=0.35pt, fill=black!30] (9.440,1.085) rectangle ++(0.17,0.17);
    \draw[fw] (2.20,0) .. controls (2.58,0) and (2.48,0.39) .. (2.80,0.39);
    \slab{2.85}{0.13}{0.620}{32}{0.39}
    \slab{3.17}{0.13}{0.570}{46}{0.39}
    \slab{3.49}{0.13}{0.520}{60}{0.39}
    \slab{3.81}{0.13}{0.418}{74}{0.39}
    \begin{scope}
      \clip[rounded corners=1.5pt] (5.850,0.095) rectangle (6.900,0.685);
      \node[inner sep=0pt] at (6.375,0.390) {\includegraphics[width=1.050cm]{figures/ov_y.jpg}};
    \end{scope}
    \draw[black!30, line width=0.4pt, rounded corners=1.5pt] (5.850,0.095) rectangle (6.900,0.685);
    \draw[fw] (4.06,0.39) -- (5.800,0.39) node[midway, above=0.5pt, lab, text=lrnD] {$\downarrow 2$};
    \draw[fw] (6.93,0.39) -- (7.13,0.39);
    \shade[left color=cdc!72, right color=cdc!100!black, draw=cdc!70!black, line width=0.45pt, rounded corners=1pt] (7.15,0.14) -- (7.15,0.64) -- (8.05,0.53) -- (8.05,0.25) -- cycle;
    \draw[black!55, line width=0.35pt, fill=black!88] (8.080,0.305) rectangle ++(0.17,0.17);
    \draw[black!55, line width=0.35pt, fill=white] (8.250,0.305) rectangle ++(0.17,0.17);
    \draw[black!55, line width=0.35pt, fill=black!88] (8.420,0.305) rectangle ++(0.17,0.17);
    \draw[black!55, line width=0.35pt, fill=black!88] (8.590,0.305) rectangle ++(0.17,0.17);
    \draw[black!55, line width=0.35pt, fill=white] (8.760,0.305) rectangle ++(0.17,0.17);
    \draw[black!55, line width=0.35pt, fill=white] (8.930,0.305) rectangle ++(0.17,0.17);
    \draw[black!55, line width=0.35pt, fill=black!88] (9.100,0.305) rectangle ++(0.17,0.17);
    \draw[fw] (9.310,0.39) .. controls (9.970,0.39) and (10.50,0) .. (11.02,0);
    \draw[fw] (2.20,0) .. controls (2.58,0) and (2.48,-0.39) .. (2.80,-0.39);
    \slab{2.85}{0.13}{0.620}{32}{-0.39}
    \slab{3.17}{0.13}{0.570}{46}{-0.39}
    \slab{3.49}{0.13}{0.520}{60}{-0.39}
    \slab{3.81}{0.13}{0.279}{74}{-0.39}
    \begin{scope}
      \clip[rounded corners=1.5pt] (6.200,-0.587) rectangle (6.900,-0.193);
      \node[inner sep=0pt] at (6.550,-0.390) {\includegraphics[width=0.700cm]{figures/ov_y.jpg}};
    \end{scope}
    \draw[black!30, line width=0.4pt, rounded corners=1.5pt] (6.200,-0.587) rectangle (6.900,-0.193);
    \draw[fw] (4.06,-0.39) -- (6.150,-0.39) node[midway, above=0.5pt, lab, text=lrnD] {$\downarrow 3$};
    \draw[fw] (6.93,-0.39) -- (7.13,-0.39);
    \shade[left color=cdc!72, right color=cdc!100!black, draw=cdc!70!black, line width=0.45pt, rounded corners=1pt] (7.15,-0.64) -- (7.15,-0.14) -- (8.05,-0.25) -- (8.05,-0.53) -- cycle;
    \draw[black!22, line width=0.35pt, fill=black!30] (8.080,-0.475) rectangle ++(0.17,0.17);
    \draw[black!22, line width=0.35pt, fill=white] (8.250,-0.475) rectangle ++(0.17,0.17);
    \draw[black!22, line width=0.35pt, fill=black!30] (8.420,-0.475) rectangle ++(0.17,0.17);
    \draw[black!22, line width=0.35pt, fill=black!30] (8.590,-0.475) rectangle ++(0.17,0.17);
    \draw[black!22, line width=0.35pt, fill=white] (8.760,-0.475) rectangle ++(0.17,0.17);
    \draw[fw] (2.20,0) .. controls (2.58,0) and (2.48,-1.17) .. (2.80,-1.17);
    \slab{2.85}{0.13}{0.620}{32}{-1.17}
    \slab{3.17}{0.13}{0.570}{46}{-1.17}
    \slab{3.49}{0.13}{0.520}{60}{-1.17}
    \slab{3.81}{0.13}{0.209}{74}{-1.17}
    \begin{scope}
      \clip[rounded corners=1.5pt] (6.375,-1.318) rectangle (6.900,-1.022);
      \node[inner sep=0pt] at (6.638,-1.170) {\includegraphics[width=0.525cm]{figures/ov_y.jpg}};
    \end{scope}
    \draw[black!30, line width=0.4pt, rounded corners=1.5pt] (6.375,-1.318) rectangle (6.900,-1.022);
    \draw[fw] (4.06,-1.17) -- (6.325,-1.17) node[midway, above=0.5pt, lab, text=lrnD] {$\downarrow 4$};
    \draw[fw] (6.93,-1.17) -- (7.13,-1.17);
    \shade[left color=cdc!72, right color=cdc!100!black, draw=cdc!70!black, line width=0.45pt, rounded corners=1pt] (7.15,-1.42) -- (7.15,-0.92) -- (8.05,-1.03) -- (8.05,-1.31) -- cycle;
    \draw[black!22, line width=0.35pt, fill=black!30] (8.080,-1.255) rectangle ++(0.17,0.17);
    \draw[black!22, line width=0.35pt, fill=white] (8.250,-1.255) rectangle ++(0.17,0.17);
    \draw[black!22, line width=0.35pt, fill=black!30] (8.420,-1.255) rectangle ++(0.17,0.17);
    \draw[black!22, line width=0.35pt, fill=black!30] (8.590,-1.255) rectangle ++(0.17,0.17);
    \node[lab, text=lrnD, font=\footnotesize\bfseries] at (3.43,-2.07) {$\boldsymbol{f}_{\!s}$, learned, one per $(s,\mathrm{QP})$};
    \node[lab, text=cdc!85!black] at (7.60,1.63) {encoders};
    \node[lab, text=black!55] at (8.93,1.63) {bitstreams};
    \node[lab, text=cdc!85!black] at (9.15,-1.50) {rate $R$};
    \fill[black, opacity=0.13] (11.08,-0.26) -- (11.08,0.20) -- (12.38,0.40) -- (12.38,-0.46) -- cycle;
    \shade[left color=cdc!100!black, right color=cdc!72, draw=cdc!70!black, line width=0.5pt, rounded corners=1.5pt]
      (11.05,-0.23) -- (11.05,0.23) -- (12.35,0.43) -- (12.35,-0.43) -- cycle;
    \node[text=white, font=\footnotesize\bfseries] at (11.74,0) {decoder};
    \begin{scope}
      \clip[rounded corners=1.5pt] (12.600,-0.295) rectangle (13.650,0.295);
      \node[inner sep=0pt] at (13.125,0.000) {\includegraphics[width=1.050cm]{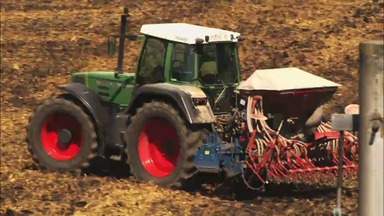}};
    \end{scope}
    \draw[black!30, line width=0.4pt, rounded corners=1.5pt] (12.600,-0.295) rectangle (13.650,0.295);
    \node[lab] at (13.125,-0.50) {$\hat{\boldsymbol{y}}$};
    \draw[fw] (12.39,0) -- (12.560,0);
    \node[blk=gx, minimum width=1.5cm, minimum height=0.95cm] (g) at (14.65,0) {};
    \draw[gx!45, line width=0.4pt] (14.09,-0.20) -- (15.21,-0.20);
    \draw[gx, line width=0.9pt, line join=round] (14.110,-0.200) -- (14.123,-0.201) -- (14.137,-0.203) -- (14.151,-0.206) -- (14.164,-0.210) -- (14.178,-0.214) -- (14.191,-0.219) -- (14.204,-0.224) -- (14.218,-0.229) -- (14.232,-0.233) -- (14.245,-0.237) -- (14.258,-0.241) -- (14.272,-0.243) -- (14.286,-0.244) -- (14.299,-0.244) -- (14.312,-0.242) -- (14.326,-0.238) -- (14.340,-0.233) -- (14.353,-0.224) -- (14.367,-0.214) -- (14.380,-0.200) -- (14.393,-0.183) -- (14.407,-0.162) -- (14.421,-0.137) -- (14.434,-0.110) -- (14.447,-0.080) -- (14.461,-0.048) -- (14.475,-0.015) -- (14.488,0.019) -- (14.502,0.053) -- (14.515,0.087) -- (14.529,0.121) -- (14.542,0.153) -- (14.556,0.183) -- (14.569,0.211) -- (14.582,0.236) -- (14.596,0.258) -- (14.610,0.275) -- (14.623,0.289) -- (14.636,0.297) -- (14.650,0.300) -- (14.664,0.297) -- (14.677,0.289) -- (14.691,0.275) -- (14.704,0.258) -- (14.718,0.236) -- (14.731,0.211) -- (14.745,0.183) -- (14.758,0.153) -- (14.771,0.121) -- (14.785,0.087) -- (14.799,0.053) -- (14.812,0.019) -- (14.825,-0.015) -- (14.839,-0.048) -- (14.853,-0.080) -- (14.866,-0.110) -- (14.880,-0.137) -- (14.893,-0.162) -- (14.907,-0.183) -- (14.920,-0.200) -- (14.934,-0.214) -- (14.947,-0.224) -- (14.960,-0.233) -- (14.974,-0.238) -- (14.988,-0.242) -- (15.001,-0.244) -- (15.014,-0.244) -- (15.028,-0.243) -- (15.042,-0.241) -- (15.055,-0.237) -- (15.069,-0.233) -- (15.082,-0.229) -- (15.096,-0.224) -- (15.109,-0.219) -- (15.123,-0.214) -- (15.136,-0.210) -- (15.149,-0.206) -- (15.163,-0.203) -- (15.177,-0.201) -- (15.190,-0.200);
    \begin{scope}[shift={(15.21,0.27)}]
      \draw[gx, line width=0.8pt] (-0.045,0) -- (-0.045,0.05) arc[start angle=180, end angle=0, radius=0.045] -- (0.045,0);
      \fill[gx, rounded corners=0.6pt] (-0.075,-0.085) rectangle (0.075,0.02);
    \end{scope}
    \node[lab, text=gx, font=\footnotesize\bfseries] at (14.65,-0.76) {$\boldsymbol{g}$, fixed bicubic};
    \draw[fw] (13.690,0) -- (g.west);
    \draw[fw] (g.east) -- (16.160,0) node[midway, above=2pt, lab, text=gx] {$\uparrow 2$};
    \begin{scope}
      \clip[rounded corners=2pt] (16.200,-0.492) rectangle (17.950,0.492);
      \node[inner sep=0pt] at (17.075,0.000) {\includegraphics[width=1.750cm]{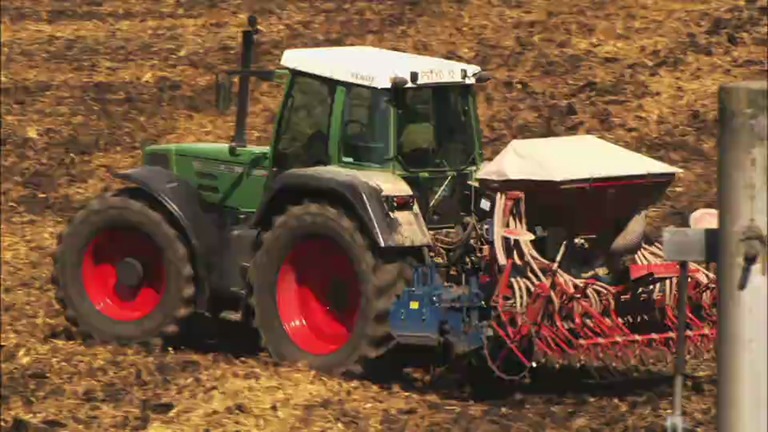}};
    \end{scope}
    \draw[black!30, line width=0.4pt, rounded corners=2pt] (16.200,-0.492) rectangle (17.950,0.492);
    \node[lab] at (17.075,-0.70) {$\hat{\boldsymbol{x}}$};
    \draw[cdc, line width=0.6pt, decorate, decoration={brace, mirror, amplitude=4pt}] (7.15,-1.92) -- (12.42,-1.92);
    \node[lab, text=cdc!80!black] at (9.79,-2.27) {codec $\phi$: x264, x265, VVenC};
  \end{tikzpicture}
  \caption{Learned downscaling in an ABR pipeline, on a frame of Tractor. On the
    server, one learned downscaler $f_s$ per scale factor $s$ (and per QP) replaces
    the usual fixed filter and produces one representation, and each representation
    is encoded by the codec $\phi$ into its own bitstream, of rate $R$. The client
    selects one of them according to its bandwidth, decodes it, and upscales it with a fixed
    upscaler $g$.}
  \label{fig:pipeline}
\end{figure*}

Downscaling is one of the most common operations in image and video
processing. In adaptive bitrate (ABR)
streaming~\cite{stockhammer2011dash,Sodagar2011DASH}, the server downscales
each source into several resolutions and encodes each of them into a
representation, and the client decodes the one that fits its bandwidth and
upscales it to the display (Fig.~\ref{fig:pipeline}). Since encoding a
downscaled video often gives higher quality than native-resolution coding at
the same bitrate~\cite{Bruckstein2003,Afonso2019ViSTRA,Zhang2021ViSTRA2},
downscaling is part of the coding chain rather than a mere preprocessing step.
Yet it is usually a fixed anti-aliasing filter, such as bicubic or Lanczos,
designed from sampling theory alone: it ignores the client upscaler, which
attenuates high frequencies, and the codec, which discards the details it
cannot afford at low bitrate. Learned downscalers trained end to end can
account for both~\cite{CNN-CR,Chen2024,ACN,Google2024,pesnel2025pcs}, but they
differ in architecture, upscaler, codec, and evaluation, so their gains are
hard to compare, and what these networks learn is not understood. Two
questions remain open: \emph{what does a learned downscaler compute, and how
does the codec change it?}

We answer them by reading the filters that the network learns. Without
compression, the MSE-optimal linear downscaler for a fixed linear upscaler is
its pseudoinverse~\cite{UnserAldroubi1994,Unser2000Sampling,NehabHoppe2014}.
With compression, no such reference exists, and the codec blocks the gradient.
We train networks through the real encoder with an analytic surrogate
gradient~\cite{pesnel2025pcs,pesnel2026mmsp}, and remove their biases so that
each output pixel is produced by an exact linear filter, read from the network
Jacobian~\cite{Mohan2020BiasFree}. Comparing these filters with the
pseudoinverse shows where and how the codec changes the downscaling operator.
Our contributions are:
\begin{itemize}
  \item We extend the optimality of the pseudoinverse to all downscalers,
    nonlinear ones included, so that codec-agnostic training can at best
    rediscover it, and show that a network trained without a codec converges
    to a filter whose mean lies within $0.3$\% of it.
  \item We show that codec-aware filters depart from it in a structured way:
    their cutoff drops as the QP increases, more with x264 than with VVenC,
    and more in flat regions than on edges and textures. A single direction,
    aligned with the cutoff, carries at least $69$\% of the filter variance,
    so the learned operator is close to a one-parameter family of filters.
  \item We relate these filters to rate--distortion performance with x264,
    x265, and VVenC, five quality metrics, and convex hulls over four scale
    factors. The benefit of codec-aware training depends on the encoder,
    bitrate, and metric, in line with how far its filters move from the
    pseudoinverse.
\end{itemize}
This paper extends our conference work on
SCALED~\cite{pesnel2025pcs,pesnel2026mmsp} and LoResNet~\cite{pesnel2026vcip}
with the codec-free bound, the effective-filter analysis, and the multi-encoder
benchmark.

\section{Problem Formulation}
\label{sec:problem}

\subsection{The ABR pipeline}

In adaptive bitrate (ABR) streaming, the server produces several
representations of the same source content at different resolutions.
Each representation follows the same processing chain:
\begin{equation}
  \boldsymbol{y}_s = f_s(\boldsymbol{x}),
  \qquad
  \boldsymbol{b}_s = \phi_{\mathrm{enc}}(\boldsymbol{y}_s),
  \qquad
  \hat{\boldsymbol{x}}_s =
  g_s\big(\phi_{\mathrm{dec}}(\boldsymbol{b}_s)\big),
  \label{eq:pipeline}
\end{equation}
where $\boldsymbol{x}$ is the source, $f_s$ the server-side downscaler
at scale factor $s$, and $\boldsymbol{y}_s$ the resulting
low-resolution signal. The encoder $\phi_{\mathrm{enc}}$ produces a
bitstream $\boldsymbol{b}_s$, which is decoded by
$\phi_{\mathrm{dec}}$. The client-side upscaler $g_s$ then reconstructs
the content at the source resolution. For convenience, we denote the
complete encoding and decoding process by
$\phi = \phi_{\mathrm{dec}} \circ \phi_{\mathrm{enc}}$.

We assume a fixed client-side upscaler, since modifying it would require
changes to existing clients. This leaves server-side downscaling available
for optimization independently of the codec and client.

\subsection{End-to-end optimization}

The quality perceived by the viewer depends on the complete
processing chain. For a given scale factor $s$ and a fixed codec
configuration (e.g., QP), the ideal downscaler minimizes the expected
end-to-end rate--distortion cost:
\begin{equation}
  \min_{f_s}\;
  \mathbb{E}_{\boldsymbol{x}}
  \left[
    D\big(
      \boldsymbol{x},
      g_s(\phi(f_s(\boldsymbol{x})))
    \big)
    + \lambda R\big(
      \phi_{\mathrm{enc}}(f_s(\boldsymbol{x}))
    \big)
  \right],
  \label{eq:rd}
\end{equation}
where $D$ is a distortion measure, $R$ is the bitrate of the encoded
bitstream, and $\lambda$ controls the trade-off between distortion
and bitrate. The expectation is taken over the source videos used
for training.

The rate term is optional. When $\lambda = 0$, the downscaler
minimizes reconstruction distortion at a fixed codec configuration,
without explicitly controlling the bitrate.
When $\lambda > 0$, it also explicitly penalizes the bitrate,
typically through a differentiable rate estimate $\hat{R}$ during
training.

In practice, existing downscalers approximate the solution to
problem~\eqref{eq:rd} because of codec non-differentiability and computational
constraints.

\subsection{Accounting for the processing chain}
\label{sec:pipeline-awareness}

Downscalers differ in how much of the processing chain their design or
training accounts for. Signal-aware methods filter the source according to
sampling or local image properties, without considering the codec.
Upscaler-aware methods also account for the reconstruction operator, as in
the pseudoinverse or networks trained through a fixed upscaler. Codec-aware
methods additionally account for compression, either through a codec model
or by retaining the real codec in the training loop. Distillation can
transfer this behavior to a student without running the codec during
student training.

Table~\ref{tab:taxonomy} summarizes the methods reviewed in
Sections~\ref{sec:agnostic} and~\ref{sec:aware} according to the components
they consider. Section~\ref{sec:effective-filters} then examines how including
the codec changes the learned filters and their dependence on local content.

\begin{table*}[t]
  \centering
  \caption{Downscaling methods grouped by the processing-chain components
    considered in their design or training. For handcrafted adaptive methods,
    DPID uses the signal alone, whereas perceptual downscaling also uses a
    pixel-replication upscaler.}
  \label{tab:taxonomy}
  \footnotesize
  \renewcommand{\arraystretch}{1.15}
  \setlength{\tabcolsep}{6pt}
  \begin{tabular}{@{}>{\raggedright\arraybackslash}p{3.1cm} >{\raggedright\arraybackslash}p{5.6cm} >{\raggedright\arraybackslash}p{3.3cm} >{\raggedright\arraybackslash}p{3.3cm}@{}}
    \toprule
    \textbf{Family} & \textbf{Examples}
      & \textbf{Components considered} & \textbf{Main limitation} \\
    \midrule
    Fixed kernels & bilinear, bicubic, Lanczos~\cite{MitchellNetravali,Lanczos}
      & signal & ignores the rest of the pipeline \\
    Handcrafted adaptive & DPID~\cite{DPID}, perceptual~\cite{PerceptualDownscaling}
      & signal; partial upscaler model & heuristic or perceptual criterion \\
    Pseudoinverse & Sec.~\ref{sec:pinv}, IDID~\cite{Zhang2011IDID}
      & signal, upscaler & linear, MSE only \\
    Learned, codec-agnostic & CAR~\cite{CAR}, CNN-CR~\cite{CNN-CR}, AIDN~\cite{AIDN}, ProgDownLite~\cite{Chen2024}
      & signal, upscaler & no rate, no codec \\
    Neural codec proxy & ACN~\cite{ACN}, CNN-RD~\cite{CNN-RD}, \cite{zhao2019learning,qiu2021codec,Guo2023RARN,Shangai}
      & upscaler, codec proxy & fidelity gap \\
    Simplified codec model & Sandwiched~\cite{Google2024,Guleryuz2021sandwich}
      & upscaler, simplified codec & fixed coding decisions \\
    Hybrid, learned backward & \cite{tian2021self,khan2025perceptual}
      & upscaler, real codec & proxy gradient \\
    Hybrid, analytic backward & SCALED~\cite{pesnel2025pcs,pesnel2026mmsp}
      & upscaler, real codec & first-order model \\
    Distilled from codec-aware teacher & LoResNet~\cite{pesnel2026vcip}
      & upscaler and codec via teacher & teacher-dependent target \\
    \bottomrule
  \end{tabular}
\end{table*}

\section{Signal- and Upscaler-Aware Downscaling}
\label{sec:agnostic}

\subsection{Linear anti-aliasing filters}
\label{sec:kernels}

Standard downscaling filters come from sampling theory. Downscaling has two
steps: a low-pass filter first removes the frequencies above the
Nyquist~\cite{Shannon1949} frequency of the downscaled signal, to avoid aliasing,
and the filtered signal is then decimated.
In practice, for a 1D signal $x[n]$, each output sample is
\begin{equation}
  y[m] = \sum_{k} h(ms - k)\, x[k],
  \label{eq:downsample}
\end{equation}
where $h(t) = h_0(t/s)/s$ is a continuous kernel $h_0$ stretched by $s$, so that
its cutoff follows the new Nyquist frequency $f'_{\mathrm{Ny}} = 1/(2s)$ cycles per
input pixel.
The ideal low-pass filter is a rectangular response $\operatorname{rect}$ in the frequency
domain, that is, a sinc kernel in the spatial domain, with infinite support;
practical kernels are finite
approximations that trade sharpness against ringing and
cost~\cite{Unser1999Splines,Thevenaz2000Interp}. \emph{Bilinear} is a triangle of
support $[-1,1]$, computationally inexpensive but prone to blurring. \emph{Bicubic} names a family of piecewise
cubic kernels of support $[-2,2]$~\cite{MitchellNetravali,Keys1981}. \emph{Lanczos-3}~\cite{Lanczos} is the
sinc windowed by $\operatorname{sinc}(t/3)$ on $[-3,3]$, i.e.\ $6s$ input samples
once stretched. All three are fixed and signal-aware: they ignore the upscaler,
the codec, and the local content.

\subsection{Content-adaptive handcrafted downscalers}

Several handcrafted methods adapt their filtering to local image properties.
Detail-preserving image downscaling (DPID)~\cite{DPID} computes a weighted
average of neighboring input pixels. Samples that differ more from a smoothed
local average receive larger weights, emphasizing edges and local contrast.
The method is non-iterative and uses a heuristic weighting rule.

Perceptual downscaling~\cite{PerceptualDownscaling} instead maximizes SSIM
between the input and the low-resolution image upscaled by pixel replication.
Its closed-form solution applies an adaptive unsharp mask to a box-filtered
image, preserving local mean and contrast.

Other methods optimize content-adaptive kernels so that the input can be
reconstructed from the output~\cite{Kopf2013ContentAdaptive}, or an
$\ell_0$-regularized objective~\cite{Liu2018L0Downscaling}. These methods
account for local image structure but do not model the bitrate or codec.

\subsection{Upscaler-aware downscaling: the pseudoinverse}
\label{sec:pinv}

Classical kernels are designed independently of the upscaler.
For a fixed linear upscaler without compression, MSE-optimal reconstruction
is the orthogonal projection onto the upscaler's range. This classical
result of generalized sampling theory~\cite{UnserAldroubi1994,Unser2000Sampling}
is applied to image downscaling by Nehab and Hoppe~\cite{NehabHoppe2014}.
For a 1D signal $\boldsymbol{x} \in \mathbb{R}^N$, the
downscaler~\eqref{eq:downsample} is a sparse banded matrix $A \in
\mathbb{R}^{M \times N}$, with $M = N/s$ and $A_{m,n} = h(ms - n)$. The
upscaler is a matrix $B \in \mathbb{R}^{N \times M}$ built in the same way
from the interpolation kernel. The cascade is $\hat{\boldsymbol{x}} =
BA\boldsymbol{x}$, and the MSE-optimal downscaler is
\begin{equation}
  A^* = \arg\min_{A}\;
  \mathbb{E}\big[ \|\boldsymbol{x} - BA\boldsymbol{x}\|_2^2 \big].
  \label{eq:optimal-A}
\end{equation}
A map that minimizes the error for every input also minimizes the expectation. For an
image $\boldsymbol{x}$, the best low-resolution image $\boldsymbol{y}$
minimizes $\|\boldsymbol{x} - B\boldsymbol{y}\|_2^2$. This function is convex
in $\boldsymbol{y}$, and its gradient $-2B^\top(\boldsymbol{x} -
B\boldsymbol{y})$ is zero when
\begin{equation}
  B^\top B\,\boldsymbol{y} = B^\top \boldsymbol{x}
  \label{eq:normal}
\end{equation}
(normal equations). If $B$ has full column rank, $B^\top B$ is invertible and
$\boldsymbol{y} = (B^\top B)^{-1}B^\top\boldsymbol{x}$. This is the same
linear map of $\boldsymbol{x}$ for every image, so it is also the solution
of~\eqref{eq:optimal-A}:
\begin{equation}
  A^* = (B^\top B)^{-1} B^\top = B^{+},
  \label{eq:pinv}
\end{equation}
the Moore--Penrose pseudoinverse of the upscaler. This solution does not
depend on the signal statistics: $B\boldsymbol{y} = BB^{+}\boldsymbol{x}$ is
the orthogonal projection of $\boldsymbol{x}$ onto the range of $B$. Proposition~\ref{prop:pinv} extends this optimality to nonlinear downscalers.

Two practical considerations follow. First, $(B^\top B)^{-1}$ is dense, but the
coefficients of a row of $A^*$ decay rapidly. We implement the full pseudoinverse
(P-I full) as a separable filter whose kernel is a central row of $A^*$, far from
the borders, where it does not depend on the position (up to its polyphase
structure), truncated where its coefficients fall below $10^{-10}$ (87 taps at
$s = 2$). A lower-cost variant, P-I-3, truncates this kernel to the support of
Lanczos-3, i.e.\ $[-3, 3]$ on the target grid ($6s + 1$ input taps), and
renormalizes it to a unit DC gain, so that flat regions are preserved. P-I-3 has
approximately the cost of Lanczos-3, but is not optimal under a
finite-support constraint. A filter optimized under that constraint would
depend on the signal autocorrelation $R_{xx}$. Second, the pseudoinverse is
optimal only for the cascade without a codec: it is upscaler-aware, not
codec-aware.

For the rest of the paper, the pseudoinverse downscaler
will refer to the optimal downscaler $B^{+}$ of the bicubic upscaler $B$.

\subsection{Frequency-domain view}
\label{sec:freqview}

\begin{figure}[t]
  \centering
  \includegraphics[width=\columnwidth]{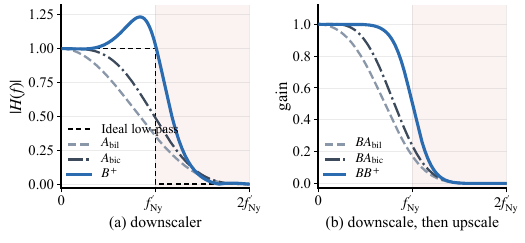}
  \caption{Downscaling by $s = 2$ in the frequency domain, in units of the new Nyquist
    frequency $f'_{\mathrm{Ny}}$ (the shaded area is above it). (a)~Frequency response of
    the bilinear and bicubic downscalers $A_{\mathrm{bil}}$ and
    $A_{\mathrm{bic}}$, of the pseudoinverse $B^{+}$ of the bicubic upscaler $B$, and of the ideal rectangular frequency response. (b)~Gain of the cascade downscaler--upscaler
    for a sinusoidal input.}
  \label{fig:freqview}
\end{figure}

Fig.~\ref{fig:freqview}(a) compares four downscalers. The ideal low-pass
response of Section~\ref{sec:kernels} preserves frequencies below
$f'_{\mathrm{Ny}}$ and removes those above it. Bilinear and bicubic kernels approximate this response
with a smooth roll-off, which attenuates the upper passband and lets part of the aliased
band through. The pseudoinverse $B^{+}$ has a flat lower passband and \emph{boosts}
the upper passband before a sharp cutoff.

This boost compensates for the upscaler's high-frequency attenuation.
Fig.~\ref{fig:freqview}(b) shows the cascade gain for a sinusoidal input.
The orthogonal projector $BB^{+}$ preserves signals in the range of $B$;
in the frequency plot, its response remains near unity over the lower
passband. The cascades $BA_{\mathrm{bic}}$ and $BA_{\mathrm{bil}}$ attenuate
these frequencies more strongly. The increased high-frequency energy
improves reconstruction without compression, but can increase the coding
cost (Section~\ref{sec:effective-filters}).

\subsection{Learned codec-agnostic downscalers}
\label{sec:learned-agnostic}

Learned downscalers replace the fixed filter by a neural network trained to
minimize the reconstruction error through the upscaler,
$\mathbb{E}\,D\big(\boldsymbol{x}, g(f(\boldsymbol{x}))\big)$, that is problem~\eqref{eq:rd}
without the codec. Some learn the downscaler and the upscaler
jointly. CAR~\cite{CAR} predicts content-adaptive resampling kernels for
the downscaler and trains it with a super-resolution network. Task-aware downscaling~\cite{Kim2018TAD} trains an encoder--decoder
pair. IRN~\cite{Xiao2020IRN} uses an invertible network, so
the upscaler is the inverse of the downscaler; AIDN~\cite{AIDN} extends
invertible downscaling to arbitrary scale factors. Others keep a fixed bicubic
upscaler, to stay compatible with existing clients. CNN-CR~\cite{CNN-CR}
learns a compact-resolution image, with a fixed upscaler or jointly with a
super-resolution network. Deep video
precoding~\cite{Bourtsoulatze2020DVP} cascades downscaling networks trained with
standard linear upscalers and selects the downscaling factor of each
segment based on content, encoder, and bitrate. ProgDownLite~\cite{Chen2024}
cascades two sub-networks that predict residuals at the input and output
resolutions; a convolution followed by a differentiable resizer gives the
non-integer factors needed by ABR ladders.

A shared feature of all these methods is that they are trained without the codec,
to avoid its non-differentiability: the learned downscaler is thus upscaler-aware but
not codec-aware. With a fixed linear upscaler and an MSE loss, they solve
the same optimization problem as the pseudoinverse~\cite{Chen2024,CNN-CR}.
This raises the question of whether learning can improve on it.

\subsection{The limit of codec-agnostic training}
\label{sec:limit}

The following proposition extends the classical least-squares
result~\cite{UnserAldroubi1994,NehabHoppe2014} to nonlinear downscalers.

\begin{proposition}
  \label{prop:pinv}
  Let $B$ be a fixed linear upscaler with full column rank, and let the
  downscaler be trained without a codec on
  $\mathcal{L}(f) = \mathbb{E}\,\|\boldsymbol{x} - Bf(\boldsymbol{x})\|_2^2$,
  where $\boldsymbol{x}$ and $f(\boldsymbol{x})$ have finite second moments.
  For every downscaler $f$, linear or not, learned or handcrafted,
  \begin{equation}
    \mathcal{L}(f) \;\geq\; \mathcal{L}(A^*\,\cdot), \qquad A^* = B^{+},
    \label{eq:prop-pinv}
  \end{equation}
  with equality if and only if $f(\boldsymbol{x}) = A^*\boldsymbol{x}$ almost
  surely. Thus, the pseudoinverse minimizes the codec-free MSE even among
  nonlinear downscalers.
\end{proposition}

\begin{IEEEproof}
Since $B$ has full column rank, $B^\top B$ is invertible and
$B^{+} = (B^\top B)^{-1}B^\top$. The matrix $P = BB^{+} = B(B^\top B)^{-1}B^\top$
is symmetric and satisfies $PB = B$, so $(I - P)B = 0$: $P$ is the orthogonal
projector onto the range of $B$. For every image $\boldsymbol{x}$ and every
low-resolution image $\boldsymbol{y}$, since $BB^{+}\boldsymbol{x} = P\boldsymbol{x}$,
\begin{equation}
  \boldsymbol{x} - B\boldsymbol{y}
  = (I - P)\boldsymbol{x} + B\big(B^{+}\boldsymbol{x} - \boldsymbol{y}\big).
  \label{eq:decomposition}
\end{equation}
The two terms of Eq.~\eqref{eq:decomposition} are orthogonal: their scalar product is
$\boldsymbol{x}^\top (I - P) B\,(B^{+}\boldsymbol{x} - \boldsymbol{y}) = 0$. Taking
$\boldsymbol{y} = f(\boldsymbol{x})$ and using
$(I - P)\boldsymbol{x} = \boldsymbol{x} - BA^*\boldsymbol{x}$, the Pythagorean
identity gives, for every $\boldsymbol{x}$,
\begin{align}
  \|\boldsymbol{x} - Bf(\boldsymbol{x})\|_2^2
  &= \|\boldsymbol{x} - BA^*\boldsymbol{x}\|_2^2
   + \|B(f(\boldsymbol{x}) - A^*\boldsymbol{x})\|_2^2
  \label{eq:pointwise}\\
  &\geq \|\boldsymbol{x} - BA^*\boldsymbol{x}\|_2^2 ,
  \label{eq:pointwise-bound}
\end{align}
with equality if and only if $f(\boldsymbol{x}) = A^*\boldsymbol{x}$, since $B$
is injective. Taking the expectation gives
\begin{equation}
  \mathcal{L}(f)
  = \mathcal{L}(A^*\,\cdot)
  + \mathbb{E}\,\|B(f(\boldsymbol{x}) - A^*\boldsymbol{x})\|_2^2 .
  \label{eq:excess}
\end{equation}
The last term is non-negative, and it is zero if and only if
$f(\boldsymbol{x}) = A^*\boldsymbol{x}$ almost surely. The supplementary material
details each step.
\end{IEEEproof}

Equation~\eqref{eq:pointwise} shows that any departure from $A^*$ adds a
nonnegative reconstruction error for each input. Under a fixed linear
upscaler and a codec-free MSE loss, content adaptation cannot improve on
$A^*$. The result does not cover jointly learned or nonlinear upscalers.

Since PSNR decreases with MSE, the pointwise bound also applies to PSNR.
P-I full provides the corresponding numerical reference
(Table~\ref{tab:donly}), subject to kernel truncation, quantization,
clipping, and border handling. The bound does not apply to SSIM, VMAF, or
LPIPS, which are not functions of squared error. Approximating $A^*$ with a
network also depends on its receptive field, since the pseudoinverse has
extended support.

Table~\ref{tab:donly} is consistent with this bound. At $s = 2$, ProgDownLite
trained without a codec reaches $31.08$\,dB, compared with $31.06$\,dB for P-I-3
and $31.12$\,dB for P-I full. At $s = 4$, ProgDownLite and P-I full have the
same PSNR to two decimal places. ProgDownLite also achieves scores close
to P-I full on the other metrics, with slightly higher VMAF at $s = 3$ and
higher LPIPS at all three scale factors. These differences are consistent
with the absence of a bound for these metrics.

\section{Codec-Aware Downscaling}
\label{sec:aware}

A careful consideration of the codec is then necessary, to avoid network convergence into a simple linear pseudo-inverse. This section explains why the codec blocks the reconstruction gradient,
reviews methods for codec-aware training, and discusses the rate term.

\subsection{Why the codec blocks the gradient}
\label{sec:codec}

For a learned downscaler $f(\cdot;\boldsymbol{\theta}_f)$, the distortion term
of problem~\eqref{eq:rd} gives, by the chain rule,
\begin{equation}
  \frac{\partial D}{\partial \boldsymbol{\theta}_f}
  = \frac{\partial D}{\partial \hat{\boldsymbol{x}}}
    \cdot \frac{\partial g}{\partial \hat{\boldsymbol{y}}}
    \cdot \frac{\partial \phi(\boldsymbol{y})}{\partial \boldsymbol{y}}
    \cdot \frac{\partial f}{\partial \boldsymbol{\theta}_f}.
  \label{eq:chain}
\end{equation}
When $\lambda > 0$, the rate proxy contributes an additional gradient.
The distortion, upscaler, and downscaler derivatives are available.
The codec derivative, however, does not provide a useful training signal.
A video codec~\cite{wiegand2003h264,sullivan2012hevc,bross2021vvc} is a
cascade of $n$ stages (prediction, transform, quantization, inverse
operations, in-loop filtering, \ldots), $\phi = \phi_n \circ \cdots \circ
\phi_1$. Its Jacobian is thus the product of the $n$ partial derivatives of
these stages:
\begin{equation}
  \frac{\partial \phi(\boldsymbol{y})}{\partial \boldsymbol{y}}
  = \prod_{i=n}^{1}
    \frac{\partial \phi_i(\boldsymbol{z}_{i-1})}
         {\partial \boldsymbol{z}_{i-1}},
  \qquad
  \boldsymbol{z}_0 = \boldsymbol{y},\;
  \boldsymbol{z}_i = \phi_i(\boldsymbol{z}_{i-1}).
  \label{eq:codec-chain}
\end{equation}
One of these stages is quantization, which maps each transform coefficient
$C_k$ to an integer level $\bar{C}_k$. Quantization is piecewise constant, so
$\partial \bar{C}_k / \partial C_k = 0$ almost everywhere. One factor
of~\eqref{eq:codec-chain} is zero, so the codec Jacobian is zero: no gradient
reaches the downscaler. Discrete coding decisions further complicate
differentiation. The derivative
$\partial\hat{\phi}/\partial\boldsymbol{y}$ of a differentiable model $\hat{\phi}$ of
the codec therefore replaces the codec Jacobian, to keep the gradient flowing.

\subsection{Replacing the codec Jacobian}
\label{sec:codec-aware}

Methods for addressing the zero-gradient problem of
Section~\ref{sec:codec} can be grouped into the following families.

\paragraph{Neural codec proxies}
The first family trains a network $\hat{\phi}_{\boldsymbol{\psi}}$ to imitate
the codec on pairs $(\boldsymbol{y}, \phi(\boldsymbol{y}))$, then trains the
downscaler through the frozen proxy:
\begin{align}
  \boldsymbol{\psi}^\star
  &= \arg\min_{\boldsymbol{\psi}}\;
    \mathbb{E}_{\boldsymbol{y}}
    \big\|\phi(\boldsymbol{y})
      - \hat{\phi}_{\boldsymbol{\psi}}(\boldsymbol{y})\big\|_2^2,
  \label{eq:proxy-fit} \\
  \boldsymbol{\theta}_f^\star
  &= \arg\min_{\boldsymbol{\theta}_f}\;
    \mathbb{E}_{\boldsymbol{x}}\,
    \mathcal{L}\Big(\boldsymbol{x},\,
      g\big(\hat{\phi}_{\boldsymbol{\psi}^\star}
        (f(\boldsymbol{x};\boldsymbol{\theta}_f))\big)\Big).
  \label{eq:proxy-train}
\end{align}
ACN~\cite{ACN} imitates the codec degradation with one network and
estimates the rate with a second one; for HEVC intra, it takes the
prediction of the real codec as input and generates only the coded residual.
CNN-RD~\cite{CNN-RD} models the JPEG distortion with a CNN and the rate
with the number of nonzero DCT coefficients, with one model per quality factor. The virtual codec
network of~\cite{zhao2019learning} imitates an image codec followed by a
post-processing network, to train a downsampling network placed before the codec, and the codec-simulation network of~\cite{qiu2021codec} imitates HEVC
intra coding to optimize a pre- and a post-processor jointly. RARN~\cite{Guo2023RARN}
downscales a video to an arbitrary resolution before encoding, through a
transformer-based virtual codec and a VAE-based rate estimate. The rescaling
framework of~\cite{Shangai} adds a reconstruction network at the decoder, and
its virtual codec network imitates both intra and inter coding. Codec
decisions depend on content, QP, and coding history. When these factors
are not represented accurately, a proxy fitted with MSE can average over
different codec outputs and smooth reconstructed details. A proxy may also
require codec- and configuration-specific training.

\paragraph{Simplified codec models}
Guleryuz~et~al.~\cite{Google2024} rebuild a
differentiable codec from standard operations: a per-block choice between inter
prediction and a simplified intra prediction (a low-pass filter, without
directional modes), an $8 \times 8$ DCT, quantization with the STE~\cite{STE}, a loop
filter modeled by a U-Net~\cite{U-Net}, and motion compensation with a
precomputed UFlow optical flow~\cite{UFlow}. Chadha and
Andreopoulos~\cite{Chadha2021DPP} also train a perceptual pre-processor
through a differentiable approximation of block-based coding. For images,
differentiable implementations of JPEG~\cite{Reich2024DiffJPEG} serve the same purpose:
deep pre-editing~\cite{Talebi2021PreEditing} trains an editing network through a
differentiable JPEG, with a network that predicts the entropy of the quantized
coefficients. Reconstructing these coding operations requires substantial
implementation effort. The resulting models simplify the codec and may not
match it: in~\cite{Google2024}, the loop-filter proxy performs better than the
HEVC loop filter.

\paragraph{Gradient-free estimators}
Another family evaluates the true codec without differentiating it. Zeroth-order
methods such as SPSA~\cite{Spall1992SPSA} estimate the gradient from random
perturbations of the input, and policy-gradient methods such as
REINFORCE~\cite{Williams1992REINFORCE} treat the codec as a black box that returns a
reward. RAPNet~\cite{RAPNet} trains a rate--distortion-aware video pre-processor with
one-step reinforcement learning.

\begin{figure}[t]
  \centering
  \includegraphics[width=\linewidth]{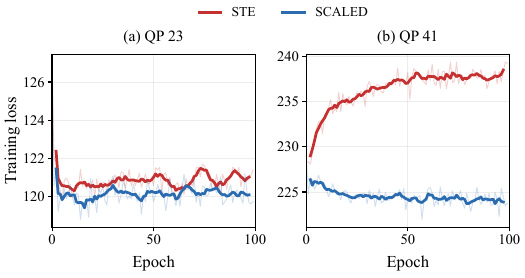}
  \caption{Training loss of ProgDownLite ($s = 2$, x264) with the STE and
    SCALED, in illustrative 100-epoch runs at QP~23 and QP~41. Thin lines:
    raw epoch losses; thick lines: five-epoch moving averages. At QP~41,
    the STE loss increases, while the SCALED loss decreases.}
  \label{fig:ste-scaled}
\end{figure}

\paragraph{Straight-through estimator}
The straight-through estimator (STE)~\cite{STE} retains the true codec in
the forward pass and replaces its Jacobian by the identity in the backward
pass,
\begin{equation}
  \hat{\phi}_{\mathrm{STE}}(\boldsymbol{y})
  = \boldsymbol{y} + \operatorname{sg}(\boldsymbol{\epsilon}),
  \qquad
  \boldsymbol{\epsilon} = \phi(\boldsymbol{y}) - \boldsymbol{y},
  \label{eq:ste}
\end{equation}
where $\operatorname{sg}(\cdot)$ is the stop-gradient operator: it returns its argument
in the forward pass and has a zero derivative in the backward pass. The forward value is
thus the true codec output, $\hat{\phi}_{\mathrm{STE}}(\boldsymbol{y}) = \phi(\boldsymbol{y})$,
and, since $\operatorname{sg}(\boldsymbol{\epsilon})$ is a constant for the gradient,
the Jacobian is $\partial\hat{\phi}_{\mathrm{STE}}/\partial\boldsymbol{y} = \mathbf{I}$.
In the runs of Fig.~\ref{fig:ste-scaled}, STE training degrades at the
higher QP: at QP~41, its loss increases while the SCALED surrogate gradient loss decreases.
This behavior is consistent with a less accurate identity-Jacobian
approximation under stronger compression.

\paragraph{Hybrid methods}
Hybrid methods retain the true codec in the forward pass and use a learned
proxy's gradient in the backward pass~\cite{tian2021self,khan2025perceptual}.
Their forward outputs are exact, while the gradient remains dependent on
the proxy approximation.

\paragraph{Analytic surrogate gradient}
SCALED~\cite{pesnel2025pcs,pesnel2026mmsp} replaces the learned proxy by a
first-order model of the codec, built from three measured
properties~\cite{pesnel2026mmsp}. Write
$\hat{\boldsymbol{y}} = \phi(\boldsymbol{y}) = \boldsymbol{y} + \boldsymbol{\epsilon}$
with $\boldsymbol{y} \in \mathbb{R}^N$, where $\boldsymbol{\epsilon}$ is the
compression error, $\bar{\boldsymbol{\epsilon}} = \bar{\epsilon}\,\mathbf{1}$ its
(nonzero) mean, and $\sigma_{\boldsymbol{\epsilon}}^2$ its variance. Real
encoders satisfy, approximately,
\begin{align}
  \phi\big(\phi(\boldsymbol{y})\big) &\approx \phi(\boldsymbol{y})
    && \text{(idempotence)}, \label{eq:idem}\\
  \phi(\boldsymbol{y} + \delta\mathbf{1}) &\approx \phi(\boldsymbol{y}) + \delta\mathbf{1}
    && \text{(shift equivariance)}, \label{eq:equiv}\\
  (\boldsymbol{\epsilon} - \bar{\boldsymbol{\epsilon}})^\top \hat{\boldsymbol{y}} &\approx 0
    && \text{(centered error $\perp$ output)}. \label{eq:orth}
\end{align}
Approximate idempotence motivates a projection model. Projecting $\boldsymbol{y}$ along
$\boldsymbol{u}$ onto the hyperplane of normal $\boldsymbol{v}$ gives
\begin{equation}
  \mathbf{P}\boldsymbol{y}
  = \boldsymbol{y} - \frac{\boldsymbol{v}^\top\boldsymbol{y}}{\boldsymbol{v}^\top\boldsymbol{u}}\,\boldsymbol{u},
  \qquad
  \mathbf{P} = \mathbf{I} - \frac{\boldsymbol{u}\,\boldsymbol{v}^\top}{\boldsymbol{v}^\top\boldsymbol{u}},
  \label{eq:proj}
\end{equation}
with $\mathbf{P}^2 = \mathbf{P}$. The codec moves $\boldsymbol{y}$ by its error, so
$\boldsymbol{u} = \boldsymbol{\epsilon}$, and the two other properties set the
normal: it must be centered (equivariance), orthogonal to $\hat{\boldsymbol{y}}$
(exact fit), and not orthogonal to $\boldsymbol{\epsilon}$. The centered error
\begin{equation}
  \boldsymbol{v}^\star = \boldsymbol{\epsilon} - \bar{\boldsymbol{\epsilon}}
  \label{eq:vstar}
\end{equation}
satisfies the centering condition by construction and the orthogonality
condition approximately by Eq.~\eqref{eq:orth}. The nondegeneracy condition
requires $\sigma_{\boldsymbol{\epsilon}} > 0$. If the measured orthogonality
is treated as exact, the model reproduces the codec output,
$\mathbf{P}\boldsymbol{y} = \hat{\boldsymbol{y}}$ (see the supplementary
derivation). For $\boldsymbol{\epsilon}$ fixed, its Jacobian is
\begin{equation}
  \mathbf{J}_{\mathrm{Proj}}
  = \mathbf{I}
  - \frac{\boldsymbol{\epsilon}\,
          (\boldsymbol{\epsilon} - \bar{\boldsymbol{\epsilon}})^\top}
         {N\,\sigma_{\boldsymbol{\epsilon}}^2}.
  \label{eq:jproj}
\end{equation}
This is the derivative of the model, not that of $\phi$, which is zero almost
everywhere. With the stop-gradient $\operatorname{sg}(\cdot)$ of the STE and
$\boldsymbol{\epsilon} = \operatorname{sg}(\phi(\boldsymbol{y})) - \boldsymbol{y}$,
the codec is replaced during training by
\begin{equation}
  \hat{\phi}(\boldsymbol{y})
  = \boldsymbol{y}
  + \operatorname{sg}(\boldsymbol{\epsilon})
    \frac{\sigma_{\boldsymbol{\epsilon}}}
         {\operatorname{sg}(\sigma_{\boldsymbol{\epsilon}})}.
  \label{eq:scaled}
\end{equation}
Its forward value is $\hat{\boldsymbol{y}}$, since
$\sigma_{\boldsymbol{\epsilon}}/\operatorname{sg}(\sigma_{\boldsymbol{\epsilon}}) = 1$,
and its Jacobian is $\mathbf{J}_{\mathrm{Proj}}$ for
$\sigma_{\boldsymbol{\epsilon}} > 0$.
A constant compression error is handled by a small regularization of
$\sigma_{\boldsymbol{\epsilon}}$, which then gives an identity Jacobian
(supplementary material).
This is the modified STE of Mack et al.~\cite{Mack}, which the
projection model justifies. The surrogate has no learned parameters, needs no
retraining per QP, and uses the actual compression error of the current
sample. Used in the end-to-end objective~\eqref{eq:rd}, the surrogate
gives two variants~\cite{pesnel2025pcs}. \emph{SCALED-D} minimizes the
distortion alone ($\lambda = 0$): the codec is in the loop at a fixed QP,
without an explicit rate penalty. \emph{SCALED-RD} adds the rate term,
$\lambda > 0$, with a differentiable
rate proxy $\hat{R}$ (Section~\ref{sec:bitrate}).
We implement SCALED-RD with the forward trick of Eq.~\eqref{eq:scaled}, with
$\sigma_{\boldsymbol{\epsilon}}$ computed separately on each plane Y, U, and V.

\subsection{The rate term}
\label{sec:bitrate}

Codec-aware training is typically performed at a fixed codec
operating point, such as a given QP, which determines the
quantization step and influences the resulting bitrate. However,
the bitrate remains content-dependent and is not explicitly
constrained. To trade rate against distortion explicitly, an
additional rate term can be included in the loss
of Eq.~\eqref{eq:rd}, through a differentiable estimate
$\hat{R}$. We distinguish two main approaches.

\emph{Sparsity-based proxies}~\cite{HeS2001,Guleryuz2021sandwich,Google2024,Said2023}
estimate the rate from penalties that encourage sparse transform coefficients.
A common proxy is
\begin{equation}
  \hat{R} =
  a \sum_i \log\!\left(1 + \frac{|c_i|}{\Delta}\right) + b,
  \label{eq:sparsity}
\end{equation}
where $c_i$ are transform coefficients before quantization,
$\Delta$ is the quantization step, and $a,b$ are calibration
parameters. This almost-everywhere differentiable penalty encourages small
transform coefficients and provides a tractable rate proxy. Such proxies are computationally inexpensive,
but they do not reproduce the prediction decisions of the encoder or its
context-adaptive entropy coding.

\emph{Entropy models}~\cite{Balle-ICLR-2017,Guo2023RARN}
estimate the coding cost from the cross-entropy of the symbols
under a learned probability model. They provide a differentiable
estimate of the rate associated with the learned coder, but do
not directly predict the bitstream size of a standard encoder,
whose coding decisions and entropy model may differ.

For inter-coded video, the rate also depends on the prediction
residual, rather than on the transform coefficients of the
current frame alone. Some differentiable video codec proxies,
such as~\cite{Google2024}, account for this effect through
motion-compensated residuals. However, their prediction and
mode-selection mechanisms remain simplified approximations
of those used by standard encoders. Since prediction tools,
transform coding, quantization, and entropy coding differ
across codecs, a rate proxy calibrated for one codec may
transfer poorly to another. The SCALED-RD models of Section~\ref{sec:benchmark}
use the video rate proxy of~\cite{Google2024}, evaluated at the quantization step of
each QP.

\section{Benchmark}
\label{sec:benchmark}

The benchmark first evaluates downscaling without compression to isolate
upscaler awareness. It then evaluates coded representations using three
encoders and the BD-Rate of convex hulls across scale factors.

\subsection{Setup}
\label{sec:benchmark-setup}

\paragraph{Methods}
We evaluate bilinear, bicubic ($a = -0.6$), and Lanczos-3 with the FFmpeg scaler, the full
pseudoinverse (P-I full), the pseudoinverse truncated to the Lanczos-3 support (P-I-3),
DPID~\cite{DPID}, perceptual downscaling~\cite{PerceptualDownscaling}, and 
ProgDownLite, trained with the parameters described in~\cite{Chen2024}.
The pseudoinverse is matched to the client-side upscaler, the bicubic
scaler of FFmpeg ($a = -0.6$), which is used for all reconstructions.
The ProgDownLite models are trained with this same upscaler.

\paragraph{Training}
The ProgDownLite models are trained on the video clips of the sandwiched-compression
dataset~\cite{Google2024} (YUV 4:4:4, $256 \times 256$ pixels, 10 frames), with one
model per scale factor, and per codec and QP for the codec-aware models. All ProgDownLite models
are trained for 300 epochs with Adam (learning rate $10^{-4}$); SCALED-D and SCALED-RD
are trained through the real encoder.
Their distortion is the mean squared error on the upscaled 4:2:0 frames, with
weights $6{:}1{:}1$ on Y, U, and V. D-only is trained in the same chain without the
codec.

\paragraph{Codec-proxy baseline}
To compare SCALED with a differentiable codec model, we train the same
ProgDownLite backbone through the simplified video codec of~\cite{Google2024}
(Section~\ref{sec:codec-aware}), with the standard STE for quantization and a
rate term weighted by $\lambda$ per QP. The real encoder is not used during
training. The proxy models are trained at QP~17, 23, and 29 only. At higher QP,
the STE that provides the backward pass of the quantization diverges at the loss
levels reached, a behavior similar to that of Fig.~\ref{fig:ste-scaled}. QP~35, 41, and
47 therefore reuse the QP~29 model.

\paragraph{Distilled student}
To test whether codec-aware gains can be retained at lower inference cost,
we include a distilled LoResNet student~\cite{pesnel2026vcip}. It processes
native YUV 4:2:0 frames with depthwise-separable convolutions. The student is
trained for 500 epochs to minimize MSE between its downscaled outputs and
those of a frozen SCALED-RD teacher, converted to the same 4:2:0 layout:
\begin{equation}
  \boldsymbol{\theta}_{\mathrm{std}}^\star
  =
  \arg\min_{\boldsymbol{\theta}_{\mathrm{std}}}
  \mathbb{E}_{\boldsymbol{x}}
  \left[
    \left\|
      f_{\mathrm{std}}(\boldsymbol{x};
      \boldsymbol{\theta}_{\mathrm{std}})
      -
      f_{\mathrm{teacher}}(\boldsymbol{x};
      \boldsymbol{\theta}_{\mathrm{teacher}})
    \right\|_2^2
  \right].
  \label{eq:kd}
\end{equation}
The teacher provides codec-aware targets without requiring the codec in the
student training loop.

\paragraph{Evaluation without a codec}
The downscaled images are upscaled without compression. We evaluate
Set5~\cite{Set5}, Set14~\cite{Set14}, BSD100~\cite{BSD100}, and
Urban100~\cite{Urban100} at $s \in \{2, 3, 4\}$ and average the scores over
the four datasets.

\paragraph{ABR evaluation}
We use 31 sequences at $1920 \times 1080$, 8-bit, YUV 4:2:0: 24 from the Xiph
collection~\cite{Xiph} and 7 from UVG~\cite{UVG} (listed in the supplementary
material). Each downscaled sequence is encoded in full with x264~\cite{x264},
x265~\cite{x265}, and VVenC~\cite{vvenc}, with the \texttt{medium} preset and its
default random-access GOP structure, in constant-QP mode with
$\mathrm{QP} \in \{17, 23, 29, 35, 41, 47\}$. The intra period is one second with
x264 and x265 and 30 frames with VVenC, and 30 frames for all codecs for the 120\,fps
sequences.
 The decoded sequences are upscaled
to $1920 \times 1080$ with the bicubic scaler of FFmpeg and compared with the source:
PSNR and SSIM~\cite{SSIM} on luma, with the FFmpeg filters, VMAF~\cite{VMAF} and
VMAF-NEG~\cite{li2020vmafneg} with libvmaf (models \texttt{vmaf\_v0.6.1} and
\texttt{vmaf\_v0.6.1neg}). LPIPS~\cite{LPIPS} is computed
using the AlexNet backbone.

\paragraph{Convex hull and BD-Rate}
To resemble an ABR ladder, each method is applied at $s \in \{3/2, 2, 3, 4\}$. For each
sequence, method, and metric (with $-$LPIPS as quality, so that higher is better),
we pool the 24 rate--quality points of the four scale
factors and six QPs, and keep their upper convex hull: the points of the upper concave
envelope, in increasing order of rate and quality. We exclude native resolution to isolate the impact of downscaling, as it provides an identical operating point for all methods.
BD-Rate~\cite{BDRate} between its hull and the hull of bicubic downscaling, the anchor,
computed with a cubic fit of the log-rate on the common quality range
(\texttt{bjontegaard} package), and averaged over sequences.

\subsection{Upscaler awareness without a codec}

\begin{table*}[t]
  \centering
  \caption{Evaluation without a codec: downscaling then bicubic upscaling,
    averaged over Set5, Set14, BSD100, and Urban100. PSNR is in dB; arrows
    indicate the preferred direction. Best in \textbf{bold},
    second best \underline{underlined}.}
  \label{tab:donly}
  \footnotesize
  \renewcommand{\arraystretch}{1.12}
  \setlength{\tabcolsep}{4pt}
  \begin{tabular}{@{}l cccc cccc cccc@{}}
    \cmidrule[0.08em]{1-13}
    & \multicolumn{4}{c}{$s = 2$}
    & \multicolumn{4}{c}{$s = 3$}
    & \multicolumn{4}{c}{$s = 4$} \\
    \cmidrule(lr){2-5} \cmidrule(lr){6-9} \cmidrule(lr){10-13}
    Method
      & PSNR$\uparrow$ & SSIM$\uparrow$ & LPIPS$\downarrow$ & VMAF$\uparrow$
      & PSNR$\uparrow$ & SSIM$\uparrow$ & LPIPS$\downarrow$ & VMAF$\uparrow$
      & PSNR$\uparrow$ & SSIM$\uparrow$ & LPIPS$\downarrow$ & VMAF$\uparrow$ \\
    \midrule
    \multicolumn{13}{@{}l}{\textit{Signal-aware}} \\
    Bilinear & 29.07 & .846 & .243 & 66.9 & 26.89 & .761 & .370 & 51.0 & 25.29 & .676 & .475 & 27.9 \\
    Bicubic & 30.15 & .876 & .201 & 79.8 & 27.38 & .781 & .355 & 64.5 & 25.84 & .702 & .453 & 45.2 \\
    Lanczos-3 & 30.49 & .884 & .184 & 83.2 & 27.59 & .789 & .347 & 69.8 & 26.01 & .709 & .444 & 52.5 \\
    \midrule
    \multicolumn{13}{@{}l}{\textit{Upscaler-aware, linear}} \\
    P-I full & \textbf{31.12} & \textbf{.901} & \textbf{.130} & \textbf{85.6} & \textbf{28.00} & \textbf{.809} & \textbf{.314} & \underline{75.6} & \textbf{26.35} & \underline{.731} & \textbf{.412} & \textbf{59.2} \\
    P-I-3 & 31.06 & \underline{.900} & \textbf{.130} & 82.6 & 27.95 & .807 & \textbf{.314} & 70.6 & \underline{26.31} & .729 & \textbf{.412} & 54.5 \\
    \midrule
    \multicolumn{13}{@{}l}{\textit{Content-adaptive}} \\
    DPID & 30.48 & .891 & .162 & 80.9 & 27.54 & .798 & .338 & 65.5 & 25.94 & .720 & .437 & 45.7 \\
    Perceptual & 30.58 & .895 & .160 & \underline{84.9} & 27.52 & \underline{.808} & .343 & 72.3 & 25.91 & \textbf{.734} & .442 & 53.5 \\
    \midrule
    \multicolumn{13}{@{}l}{\textit{Learned, codec-agnostic}} \\
    ProgDownLite~\cite{Chen2024} & \underline{31.08} & \underline{.900} & \underline{.131} & \textbf{85.6} & \underline{27.98} & \textbf{.809} & \underline{.319} & \textbf{75.7} & \textbf{26.35} & \underline{.731} & \underline{.419} & \underline{59.0} \\
    \bottomrule
  \end{tabular}
\end{table*}

Table~\ref{tab:donly} shows the benefit of matching the downscaler to the
upscaler without compression. P-I full achieves the highest PSNR at every
scale factor ($+0.6$\,dB over Lanczos-3 at
$s = 2$) and the best LPIPS. Lanczos-3 is the best signal-aware filter among the
tested ones. DPID
improves on Lanczos-3 in SSIM and LPIPS. Perceptual downscaling improves SSIM
and LPIPS over Lanczos-3, but not PSNR at $s = 3$ and $4$. This illustrates
the effect of the distortion criterion.

\subsection{ABR evaluation: convex hull over the scale factors}
\label{sec:unified}

Table~\ref{tab:unified} reports the BD-Rate of the convex hull over all the scale
factors, through the three encoders.

\begin{table*}[t]
  \centering
  \caption{Unified benchmark. BD-Rate (\%) of the convex hull over $s \in \{3/2, 2, 3, 4\}$, relative to bicubic. Lower is better. Best in \textbf{bold}, second best \underline{underlined}, over all methods in each BD-Rate column. Complexity at $s = 2$ for a 1080p YUV 4:2:0 frame. Results are averaged over valid hull pairs from the 31-sequence test set.}
  \label{tab:unified}
  \scriptsize
  \renewcommand{\arraystretch}{1.12}
  \setlength{\tabcolsep}{3pt}
  \begin{tabular}{@{}l ccccc ccccc ccccc cc@{}}
    \toprule
    & \multicolumn{5}{c}{x264} & \multicolumn{5}{c}{x265} & \multicolumn{5}{c}{VVenC} & \multicolumn{2}{c}{Complexity} \\
    \cmidrule(lr){2-6} \cmidrule(lr){7-11} \cmidrule(lr){12-16} \cmidrule(lr){17-18}
    Method & PSNR & SSIM & VMAF & V-NEG & LPIPS & PSNR & SSIM & VMAF & V-NEG & LPIPS & PSNR & SSIM & VMAF & V-NEG & LPIPS & GFLOPs & fps \\
    \midrule
    \multicolumn{18}{@{}l}{\textit{Signal-aware}} \\
    Bilinear & 13.83 & 8.83 & 29.00 & 25.73 & 13.91 & 12.52 & 6.06 & 20.79 & 18.67 & 19.46 & 12.83 & 7.05 & 23.92 & 20.59 & 10.75 & 0.019 & 2045 \\
    Bicubic & 0.00 & 0.00 & 0.00 & 0.00 & 0.00 & 0.00 & 0.00 & 0.00 & 0.00 & 0.00 & 0.00 & 0.00 & 0.00 & 0.00 & 0.00 & 0.037 & 1606 \\
    Lanczos-3 & $-$2.72 & $-$1.64 & $-$2.80 & $-$2.61 & $-$5.62 & $-$2.39 & $-$1.09 & $-$1.49 & $-$1.41 & $-$6.19 & $-$2.73 & $-$1.33 & $-$2.13 & $-$2.00 & $-$4.81 & 0.056 & 1201 \\
    DPID \cite{DPID} & 6.63 & 1.05 & 2.20 & 3.46 & $-$5.62 & 6.78 & 1.63 & 3.70 & 4.59 & $-$6.39 & 4.45 & 0.23 & 2.69 & 3.36 & $-$1.61 & 0.040 & 736 \\
    Perceptual \cite{PerceptualDownscaling} & 2.33 & $-$0.14 & $-$2.19 & $-$1.01 & $-$9.33 & 2.03 & 0.54 & 0.09 & 0.91 & $-$10.66 & $-$0.31 & $-$1.64 & $-$1.81 & $-$0.97 & $-$4.54 & 0.048 & 847 \\
    \midrule
    \multicolumn{18}{@{}l}{\textit{Upscaler-aware}} \\
    P-I full & $-$3.17 & $-$0.69 & $-$2.54 & $-$2.41 & \textbf{$-$15.91} & $-$1.82 & 1.32 & 1.55 & 1.61 & \textbf{$-$19.25} & $-$5.00 & $-$2.07 & $-$2.49 & $-$2.85 & \textbf{$-$9.93} & 0.406 & 613 \\
    P-I-3 & $-$1.68 & $-$0.14 & 7.44 & 6.79 & \underline{$-$15.25} & 0.79 & 2.33 & 13.30 & 12.15 & \underline{$-$17.72} & $-$2.86 & $-$0.45 & 10.04 & 7.95 & \underline{$-$8.91} & 0.056 & 1157 \\
    ProgDownLite, D-only & $-$3.52 & \underline{$-$1.90} & $-$3.84 & $-$3.48 & $-$13.65 & $-$2.03 & 0.66 & 1.01 & 1.32 & $-$16.64 & $-$5.12 & $-$2.35 & $-$2.41 & $-$2.87 & $-$7.50 & 596.8 & 16.1 \\
    \midrule
    \multicolumn{18}{@{}l}{\textit{Codec-aware (ProgDownLite backbone)}} \\
    SCALED-D \cite{pesnel2025pcs} & \underline{$-$4.91} & \textbf{$-$2.85} & \underline{$-$5.22} & \textbf{$-$4.52} & $-$11.77 & \underline{$-$3.87} & \textbf{$-$1.68} & \textbf{$-$2.87} & \textbf{$-$2.08} & $-$13.35 & \underline{$-$5.14} & \textbf{$-$2.53} & \underline{$-$4.69} & \underline{$-$3.74} & $-$7.75 & 596.8 & 16.1 \\
  SCALED-RD \cite{pesnel2025pcs} & \textbf{$-$5.22} & $-$1.57 & $-$2.01 & $-$2.25 & $-$6.04 & \textbf{$-$4.00} & \underline{$-$1.10} & $-$0.77 & $-$0.78 & $-$8.12 & \textbf{$-$5.15} & \underline{$-$2.50} & $-$4.65 & \underline{$-$3.74} & $-$7.73 & 596.8 & 16.1 \\
    Codec proxy \cite{Google2024} & $-$2.97 & $-$1.83 & \textbf{$-$5.48} & \underline{$-$4.33} & $-$9.29 & $-$1.97 & 0.28 & \underline{$-$2.24} & \underline{$-$1.82} & $-$11.42 & $-$3.76 & $-$1.79 & \textbf{$-$5.49} & \textbf{$-$4.85} & $-$5.76 & 596.8 & 16.1 \\
    \midrule
    \multicolumn{18}{@{}l}{\textit{Codec-aware, distilled (lightweight)}} \\
    LoResNet-medium \cite{pesnel2026vcip} & $-$4.69 & $-$1.67 & $-$1.72 & $-$1.87 & $-$7.21 & $-$3.55 & $-$0.89 & $-$0.49 & $-$0.36 & $-$9.80 & $-$4.65 & $-$2.22 & $-$4.19 & $-$3.51 & $-$4.96 & 4.73 & 123.3 \\
    \bottomrule
  \end{tabular}
\end{table*}

\paragraph{Handcrafted filters}
P-I full achieves the lowest PSNR BD-Rate among the handcrafted methods
with x264 and VVenC; Lanczos-3 performs better with x265. Truncating the
pseudoinverse (P-I-3) increases VMAF BD-Rate. DPID and perceptual downscaling
reduce LPIPS BD-Rate relative to bicubic, but offer no consistent PSNR
advantage.

\begin{figure}[t]
  \centering
  \includegraphics[width=\linewidth]{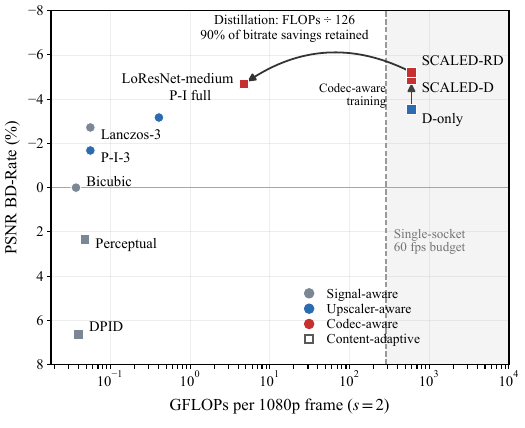}
  \caption{Quality-complexity trade-off with x264: PSNR
    convex hull BD-Rate relative to bicubic against the complexity at $s = 2$ for a 1080p frame
    (Table~\ref{tab:unified}). Bilinear ($+13.8$\%) is not shown. D-only: ProgDownLite trained
    without a codec. Arrows: codec-aware training at the same cost, then
    distillation. Shading marks the theoretical 60\,fps
    budget of one EPYC 9555 socket: 287\,GFLOPs per frame at a peak of
    17.2\,TFLOP/s~\cite{AMDEPYC9555,Cohen2024Zen5}. This is a theoretical
    reference, not a measured throughput limit.}
  \label{fig:quality-complexity}
\end{figure}

\paragraph{Learned downscalers}
D-only, SCALED-D, and SCALED-RD use the same ProgDownLite
backbone~\cite{Chen2024,pesnel2025pcs}. D-only uses one model per scale factor;
the codec-aware variants use one model per codec, QP, and scale factor.
LoResNet-medium~\cite{pesnel2026vcip} is a separate student architecture
distilled from the SCALED-RD models
(Section~\ref{sec:benchmark-setup}).
The complexity is given at $s = 2$ for a 1080p frame, in GFLOPs (one
multiply--accumulate counts as two FLOPs) and in fps. Inference is measured
with OpenVINO in FP32, with inputs in memory and without encoding, on one
AMD EPYC 9555 CPU (64 cores). These measurements concern one representation at $s = 2$.
Fig.~\ref{fig:quality-complexity} shows BD-Rate against computational cost.
The student requires far fewer FLOPs than its teacher, but the measured
speedup is smaller. This is consistent with the low arithmetic intensity of
depthwise-separable convolutions, which perform few operations per byte read.

Trained without a codec, ProgDownLite achieves scores close to those of P-I full
(Table~\ref{tab:donly}), consistent with Proposition~\ref{prop:pinv}. D-only
also stays close to P-I full with the three encoders, slightly ahead of it in
PSNR BD-Rate. Codec-aware training improves PSNR BD-Rate with x264 and x265,
while its additional PSNR benefit with VVenC is small. The student retains
most of its teacher's PSNR-based bitrate savings at a fraction of the cost.

\paragraph{Why SCALED rather than a codec proxy}
The codec proxy saves less bitrate than both SCALED models in PSNR with each
encoder, by 1.4 to 2.3 points (Table~\ref{tab:unified}), and is also behind
SCALED-D on SSIM and LPIPS.
It remains competitive on VMAF, ahead of SCALED-D with x264 and VVenC and behind
with x265, a difference we did not investigate. SCALED is also simpler: the real
encoder is in the loop, so there is no codec model to design or validate, and it
applies as is to any codec, preset, or configuration, whereas the proxy only
approximates the real codec~\cite{Google2024}. Finally, the proxy
could not be trained at the highest QPs, and is not retrained per codec, while
SCALED is trained at every QP and with each encoder. Inference costs are
identical, as the backbone is the same.

\begin{figure}[t]
  \centering
  \includegraphics[width=\columnwidth]{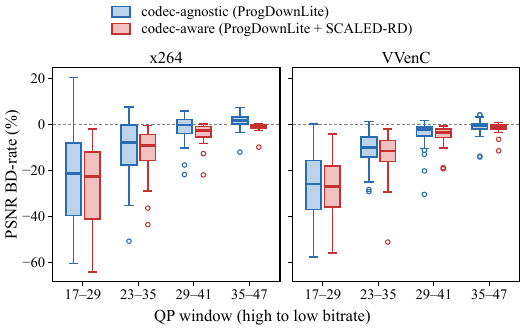}
  \caption{PSNR BD-Rate relative to bicubic at $s = 2$, computed on windows of three
    QPs, from high to low bitrate. One value per sequence; boxes give the
    interquartile range and the median, whiskers $1.5$ times the interquartile range,
    and circles the outliers. Both networks are ProgDownLite, trained without a codec
    (codec-agnostic) or with SCALED-RD (codec-aware), as in Table~\ref{tab:unified}.}
  \label{fig:qpwin}
\end{figure}

\paragraph{Codec and bitrate}
Bitrate savings vary with encoder and operating point
(Fig.~\ref{fig:qpwin}). As bitrate decreases, the codec-agnostic network's
advantage diminishes; with x264, it performs worse than bicubic for most
sequences in the lowest-bitrate window. This behavior is consistent with
the coding cost of its additional high-frequency energy. Codec-aware
training reduces the number of positive BD-Rate outliers and narrows the
interquartile range. The ranking obtained without compression therefore
does not hold across all encoders and bitrates. At low bitrates, gains
remain limited as compression dominates reconstruction error.

\subsection{Ablation: the rate term}
\label{sec:rate-ablation}

With x264 and x265, the rate term slightly reduces PSNR BD-Rate relative to
SCALED-D, but worsens SSIM, VMAF, and LPIPS BD-Rates. It moves each QP point
towards a lower rate at a small cost in PSNR, yielding only a small benefit on
the convex hull. The values of $\lambda$ were derived from sweeps,
codec-dependent scaling, and calibration of the rate proxy.
With VVenC, the retained models often use $\lambda = 0$ or very small values,
which means that the rate proxy is not adapted for latest codec.

\subsection{Robustness to the client-side upscaler}
\label{sec:upscaler-robustness}

The models were trained and the filters calibrated for bicubic upscaling.
We replace this upscaler at test time with bilinear or Lanczos-3, without
retraining, using x264 (Table~\ref{tab:upscaler}). For each upscaler, the
anchor uses bicubic downscaling followed by that same upscaler. The table
therefore measures the relative bitrate savings of each downscaler under
a change of client-side kernel. P-I full retains a PSNR-based bitrate
saving with bilinear upscaling, but its saving is smaller with Lanczos-3. SCALED-RD retains the best PSNR BD-Rate among the tested methods
with all three upscalers. Lanczos-3 gives the best average SSIM and VMAF
BD-Rates, while P-I full gives the best LPIPS BD-Rate.

\begin{table}[t]
  \centering
  \caption{BD-Rate (\%) of the convex hull over $s \in \{3/2, 2, 3, 4\}$ with
    x264 when the client-side upscaler differs from the one used for
    training. The anchor is bicubic downscaling followed by the same
    upscaler. Lower is better. Best in \textbf{bold}, second best
    \underline{underlined}, within each upscaler group. Avg.: arithmetic
    mean over the three tested upscalers, ranked separately.}
  \label{tab:upscaler}
  \scriptsize
  \setlength{\tabcolsep}{3pt}
  \begin{tabular}{@{}ll ccccc@{}}
    \toprule
    Upscaler\,$\uparrow$ & Downscaler\,$\downarrow$ & PSNR & SSIM & VMAF & V-NEG & LPIPS \\
    \midrule
    Bicubic (train.) & Lanczos-3 & $-$2.72 & \textbf{$-$1.64} & \textbf{$-$2.80} & \textbf{$-$2.61} & $-$5.62 \\
     & P-I full & \underline{$-$3.17} & $-$0.69 & \underline{$-$2.54} & \underline{$-$2.41} & \textbf{$-$15.91} \\
     & SCALED-RD & \textbf{$-$5.22} & \underline{$-$1.57} & $-$2.01 & $-$2.25 & \underline{$-$6.04} \\
    \addlinespace
    Bilinear & Lanczos-3 & $-$3.72 & \underline{$-$2.10} & \textbf{$-$2.20} & \textbf{$-$2.16} & $-$6.13 \\
     & P-I full & \underline{$-$6.01} & \textbf{$-$2.63} & \underline{$-$1.04} & \underline{$-$1.04} & \textbf{$-$17.68} \\
     & SCALED-RD & \textbf{$-$6.18} & $-$2.02 & $-$0.35 & $-$0.44 & \underline{$-$7.52} \\
    \addlinespace
    Lanczos-3 & Lanczos-3 & \underline{$-$1.94} & \textbf{$-$1.14} & \underline{$-$3.29} & \textbf{$-$3.25} & $-$4.61 \\
     & P-I full & $-$0.63 & $+$0.80 & \textbf{$-$3.42} & $-$2.44 & \textbf{$-$13.99} \\
     & SCALED-RD & \textbf{$-$4.02} & \underline{$-$0.77} & $-$3.25 & \underline{$-$3.01} & \underline{$-$5.18} \\
    \midrule
    Avg. & Lanczos-3 & $-$2.79 & \textbf{$-$1.63} & \textbf{$-$2.76} & \textbf{$-$2.67} & $-$5.45 \\
     & P-I full & \underline{$-$3.27} & $-$0.84 & \underline{$-$2.33} & \underline{$-$1.96} & \textbf{$-$15.86} \\
     & SCALED-RD & \textbf{$-$5.14} & \underline{$-$1.45} & $-$1.87 & $-$1.90 & \underline{$-$6.25} \\
    \bottomrule
  \end{tabular}
\end{table}

\section{Analysis of the Effective Filters}
\label{sec:effective-filters}

To explain how the codec changes the learned filtering, this section compares
effective filters with and without compression. The codec-free pseudoinverse
provides a reference (Section~\ref{sec:limit}) for examining how the codec
changes the cutoff and content dependence. The analyzed networks are
ProgDownLite models without bias (Section~\ref{sec:reading}) at $s = 2$: one trained
without a codec, and one per QP and codec trained with SCALED-RD ($\lambda > 0$). They
are trained separately from the models of Table~\ref{tab:unified}.
\begin{figure*}[!t]
  \centering
  \includegraphics[width=0.85\textwidth]{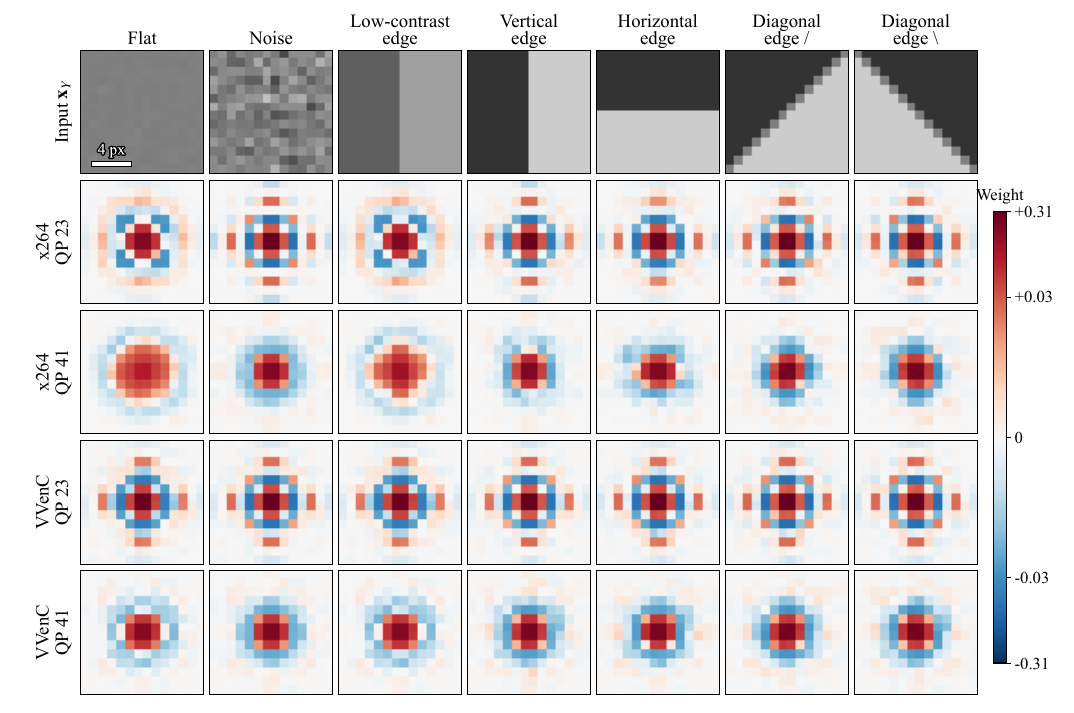}
  \caption{Mean effective filter $\bar{\mathbf{W}}$ of a learned downscaler
    ($s = 2$) for synthetic luma inputs
    $\mathbf{x}_Y$ (columns), for downscalers trained with x264 and VVenC at
    two quantization parameters (rows). The
    filters are recovered from the Jacobian of the network
    (Section~\ref{sec:reading}). All kernel rows share one symmetric
    logarithmic color scale with a linear region around zero. With x264, at QP~23 the filter has a
    narrow center and negative lobes; at QP~41 it is wider and smoother, and
    depends more on the content. With VVenC, the filter at QP~41 is more
    compact and varies less across the patterns.}
  \label{fig:effective-filters}
\end{figure*}

\begin{figure}[t]
  \centering
  \includegraphics[width=\linewidth]{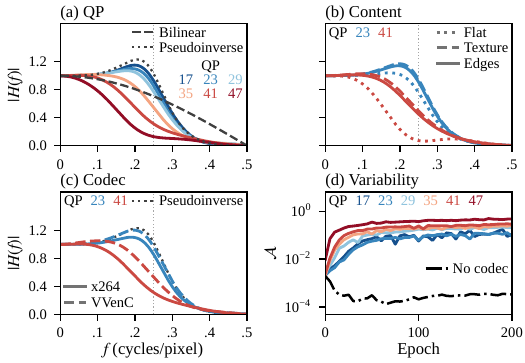}
  \caption{Effective-filter analysis of ProgDownLite on natural content
    ($s = 2$): (a)~QP, (b)~content, and (c)~codec dependence;
    (d)~filter variability $\mathcal{A}$ during training
    (Eq.~\eqref{eq:variability}). Panels (a,b,d) use x264; (b,c) use
    QP~23 and QP~41. Colors denote QP throughout. Black dash-dotted:
    without a codec. Vertical dotted lines: downscaled Nyquist frequency
    ($0.25$ cycles/input pixel).}
  \label{fig:freq}
\end{figure}

\subsection{Extracting effective filters}
\label{sec:reading}

A learned downscaler is nonlinear and has no single kernel. ProgDownLite
has convolutions, linear resampling
(bilinear), and ReLU activations. We train it without bias, as the bias-free
denoisers of~\cite{Mohan2020BiasFree}, only for kernel analysis, without noticing a performance gap with biased network used in the benchmark. The bias-free network
is thus piecewise linear and positively homogeneous, such that
$f_\theta(\alpha\boldsymbol{x}) = \alpha f_\theta(\boldsymbol{x})$ for
$\alpha > 0$. At differentiable inputs, Euler's identity gives
\begin{equation}
  f_\theta(\boldsymbol{x}) = \mathbf{J}_f(\boldsymbol{x})\,\boldsymbol{x},
  \qquad
  y_p = \big\langle \frac{\partial y_p}{\partial \boldsymbol{x}},\, \boldsymbol{x} \big\rangle,
  \label{eq:effective-filter}
\end{equation}
where $y_p$ is the output at position $p$. The row $\mathbf{j}_p$ of the
Jacobian is the exact linear filter that produces $y_p$, as a row of
$A^*$ does for the pseudoinverse.

We obtain $\mathbf{j}_p$ by backpropagating $y_p$ to the input. For the
analysis, we extract its luma-to-luma block in a $40 \times 40$ window
(receptive field about $\pm 16$ input pixels for ProgDownLite at $s = 2$).
This block describes the luma contribution to a luma output; the full row
also includes the chroma contributions. We align the local filters on the
same input grid and denote their $40 \times 40$ kernels by $\mathbf{W}_p$.
For each content class, we average them over a set $\Omega$ of windows:
\begin{equation}
  \bar{\mathbf{W}} = \frac{1}{|\Omega|} \sum_{p \in \Omega}
  \mathbf{W}_p(\boldsymbol{x})
  \;\approx\; \mathbb{E}\big[\mathbf{W}_p(\boldsymbol{x})\big],
  \label{eq:mean-filter}
\end{equation}
where the expectation is over inputs and positions within the class. This is
the mean local kernel, rather than the full network Jacobian. To compute
its frequency response, we take the 2D discrete Fourier transform of the
$40 \times 40$ kernel $\bar{\mathbf{W}}$, zero-padded to $K \times K$ with
$K = 512$:
\begin{equation}
  \begin{aligned}
  H[u, v] &= \sum_{m,n} \bar{\mathbf{W}}[m, n]\,
    e^{-\mathrm{j}\, 2\pi (um + vn)/K}, \\
  |H(f)| &= \tfrac{1}{2}\Big( \big|H[u, 0]\big|
    + \big|H[0, u]\big| \Big),
    \quad f = \tfrac{u}{K},
  \end{aligned}
  \label{eq:freq-response}
\end{equation}
with $u = 0, \ldots, K/2$. The frequency $f$ is in cycles per pixel of the
input grid, so $f'_{\mathrm{Ny}} = 0.25$ for $s = 2$. $|H(f)|$ is the mean of
the horizontal and the vertical slices of the 2D response, and $H(0)$ is the
sum of the coefficients of $\bar{\mathbf{W}}$, the DC gain.

For the variance and covariance analysis below, we vectorize each local
kernel as $\mathbf{w}_p = \operatorname{vec}(\mathbf{W}_p)$ and its mean as
$\bar{\mathbf{w}} = \operatorname{vec}(\bar{\mathbf{W}})$.
We measure content dependence by the relative variance of the local filters
around their mean,
\begin{equation}
  \mathcal{A} =
  \frac{\mathbb{E}\,\|\mathbf{w}_p - \bar{\mathbf{w}}\|_2^2}
       {\|\bar{\mathbf{w}}\|_2^2},
  \label{eq:variability}
\end{equation}
estimated on 1600 windows of $40 \times 40$ pixels taken from 64 natural
frames, every five epochs during training. It is zero for a fixed linear
filter at aligned interior positions. To characterize the directions of
variation, we compute the eigenvalues
$\mu_1 \geq \mu_2 \geq \cdots$ of their covariance matrix
$\mathbf{C} = \mathbb{E}\big[(\mathbf{w}_p - \bar{\mathbf{w}})(\mathbf{w}_p - \bar{\mathbf{w}})^\top\big]$
and the share of the variance carried by the $i$-th principal direction,
\begin{equation}
  \rho_i = \frac{\mu_i}{\sum_k \mu_k} = \frac{\mu_i}{\operatorname{tr}\mathbf{C}},
  \label{eq:pca-share}
\end{equation}
where $\operatorname{tr}\mathbf{C} = \mathbb{E}\,\|\mathbf{w}_p - \bar{\mathbf{w}}\|_2^2$
is the numerator of Eq.~\eqref{eq:variability}. We estimate $\rho_i$ on $6076$ windows
taken from the $31$ test sequences, with a bootstrap over the sequences for the
confidence interval (protocol in the supplementary material). To relate the first direction to the filter cutoff, we
use the projection $a_p = (\mathbf{w}_p - \bar{\mathbf{w}})^\top \mathbf{v}_1$ on the
first eigenvector $\mathbf{v}_1$ of $\mathbf{C}$, and the cutoff of $\mathbf{w}_p$, the first
frequency where $|H|$ falls below half of its DC value (-6 dB).

Fig.~\ref{fig:effective-filters} uses synthetic inputs: a flat area, white noise, a
low-contrast edge, and edges with vertical, horizontal, or diagonal orientation, with
random contrast, polarity, sharpness, and subpixel shift, for the downscalers trained at QP~23 and
QP~41. Fig.~\ref{fig:freq} uses 24 natural crops of $384 \times 384$ pixels from
CrowdRun, ParkJoy, and Sunflower. Each image provides 49 windows of $40 \times 40$
pixels on a regular grid. For Fig.~\ref{fig:freq}(b), each window is assigned to a
content class (flat, texture, or edge) from the structure tensor of its central
patch, with manually selected thresholds, so this panel shows trends rather than a precise
partition.

\subsection{Without a codec, is the filter the pseudoinverse?}
\label{sec:q-pinv}

\emph{The learned filter closely approximates the pseudoinverse, and the
codec-aware filter moves towards it as QP decreases.} Without a codec, $\mathcal{A}$
quickly drops and stays below $4 \cdot 10^{-4}$ (Fig.~\ref{fig:freq}(d)), close to
the value $0$ of a linear filter such as the pseudoinverse. 
On the 1176 natural windows, this mean filter is within
$0.3$\% of the pseudoinverse of the training upscaler (relative $L_2$ norm).
The network is thus close to a fixed linear filter, consistent with
Eq.~\eqref{eq:excess}. These measurements do not isolate the causes of the
small residual variability.

As compression weakens and the rate penalty becomes negligible, the training
objective approaches the codec-free MSE objective of
Proposition~\ref{prop:pinv}. From QP~47 to QP~17, the response moves toward the
pseudoinverse and its peak above unity grows, without reaching it
(Fig.~\ref{fig:freq}(a)). At QP~23 (Fig.~\ref{fig:effective-filters}), the filter
resembles the pseudoinverse across the displayed inputs and both codecs:
a positive center, a negative ring, and positive side lobes along the axes.
This structure compensates for the bicubic upscaler's attenuation and is
similar to that of the separable reference.

\subsection{How does the codec move the cutoff?}
\label{sec:q-cutoff}

\emph{The cutoff decreases as QP increases, with a smaller change for VVenC
than for x264.} The observed cutoff reflects a trade-off between retaining
detail and reducing coding cost. At high bitrates, the learned filter
compensates for the upscaler and remains close to $A^*$. At low bitrates,
quantization suppresses more high-frequency detail. Smoothing these
components before encoding can reduce coding cost and artifacts. In this
regime, the learned filters depart from $A^*$
(Figs.~\ref{fig:freq}(a) and~\ref{fig:effective-filters}). With x264 at QP~41 and QP~47, it attenuates
more than the bilinear kernel, indicating stronger low-pass filtering than
the tested classical kernels. Codec-agnostic learning loses part of its bitrate savings at low bitrate
(Fig.~\ref{fig:qpwin}).
These results support using filters matched to the operating point of each
ABR representation.

The trade-off depends on the codec. With VVenC, the learned filters remain closer to \(B^{+}\) (Fig.~\ref{fig:freq}(c)). Note that, while the inference models include a bias term, the models used for the frequency analysis were retrained without bias, without any noticeable performance degradation. This distinction should be kept in mind when relating the filter analysis to the benchmark results in Table~\ref{tab:unified}, which uses separately trained models. The limited additional PSNR benefit of codec-aware training is qualitatively consistent with the observed filter behavior, although the different training protocols prevent a direct comparison. Content adaptation may also contribute to the perceptual gains, but its contribution is not isolated by these experiments.

\subsection{Does the filter depend on the content?}
\label{sec:q-content}

\emph{Yes, mostly at low bitrate, with one dominant direction of variation.}
With a fixed linear upscaler and a codec-free MSE loss, the minimizer has
the constant Jacobian $A^*$. Including compression in SCALED-RD changes the
objective and does not impose a linear minimizer. In the analyzed
codec-aware networks, filter variability $\mathcal{A}$ increases during
training, particularly at high QP (Fig.~\ref{fig:freq}(d)).

The adaptation follows local structure (Figs.~\ref{fig:effective-filters}
and~\ref{fig:freq}(b)): flat regions have a lower cutoff, whereas textures
and edges retain a higher cutoff. This behavior is consistent with
stronger smoothing in regions where it incurs little distortion, and
detail preservation near structures. The effect is small at QP~23, larger
at QP~41, and weaker with VVenC than with x264
(Section~\ref{sec:q-cutoff}). Smoothing may also help explain the smaller
LPIPS bitrate savings relative to P-I full (Table~\ref{tab:unified}),
although its contribution is not isolated by these measurements.

\begin{figure}[t]
  \centering
  \includegraphics[width=\linewidth]{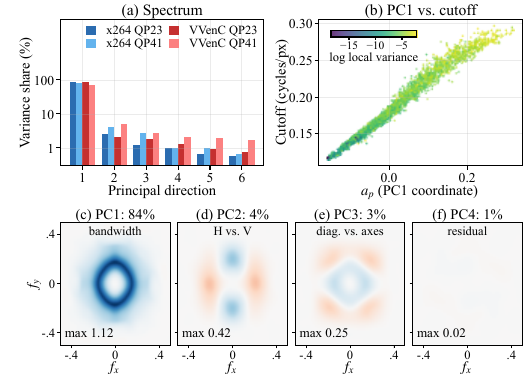}
  \caption{Principal directions of the local filters. (a)~Share of the variance
    carried by the first six directions, for x264 and VVenC at QP~23 and QP~41.
    (b)~Coordinate $a_p$ on the first direction against the cutoff of the local
    filter, colored by the local variance of the input (x264, QP~41).
    (c)--(f)~Change of the frequency response, $|H(\bar{\mathbf{w}} + 2\sigma_k \mathbf{v}_k)| -
    |H(\bar{\mathbf{w}} - 2\sigma_k \mathbf{v}_k)|$, divided by the DC gain, for the first
    four directions (x264, QP~41), on the same color scale. The percentage is the share of
    the variance, and ``max'' the largest absolute change.}
  \label{fig:pcs}
\end{figure}

One direction dominates the adaptation, and it is the cutoff. It carries most of the
variance of the filters ($\rho_1 \geq 0.69$ in all cases, Fig.~\ref{fig:pcs}(a)), and the
projection $a_p$ on it is almost a monotonic function of the cutoff (Spearman correlation
$\geq 0.91$, Fig.~\ref{fig:pcs}(b)). The cutoff follows the local variance of the input
(correlation $0.5$ to $0.7$): the network widens its passband where the signal is strong.

The other directions only reshape the passband and have $\rho_i \leq 0.05$ ($i \geq 2$).
With x264 at QP~41, they trade the horizontal against the vertical bandwidth and the diagonals
against the axes (Fig.~\ref{fig:pcs}(d,e)). The next directions have a negligible effect on $|H|$,
and we do not interpret them. The learned family of filters is thus close to one
parameter, the cutoff, with a minor orientation correction.

These observations suggest approximating the learned operator
with a family of filters controlled by a cutoff parameter. A lightweight
downscaler could predict one value per position to interpolate between two
kernels. Relating the distance to $B^{+}$ and the variability to the BD-Rate gain
per QP and codec is future work.

\section{Conclusion}
\label{sec:conclusion}

For a fixed linear upscaler and an MSE loss, no downscaler can outperform the
pseudoinverse in the absence of compression. Effective-filter analysis
identifies what the network learns under each training regime. Without a
codec, the analyzed network approximates a fixed pseudoinverse filter. With
a codec, its filters depend on QP, codec, and local content, with variation
dominated by a direction associated with the cutoff.

In our controlled experiments, the
benefit of codec-aware training depends on the encoder, operating point, and
quality metric. With x264 and x265, an explicit rate penalty slightly reduces
PSNR BD-Rate but worsens SSIM, VMAF, and LPIPS BD-Rates. A distilled student
retains about 90\% of its teacher's PSNR-based bitrate savings with these
encoders while reducing the FLOP count by a factor of 126 at $s = 2$.

When PSNR is the primary objective, LoResNet-medium provides a lightweight
option with x264 and x265. SCALED-D gives the best SSIM and VMAF results among
the evaluated learned models, whereas P-I full gives the best LPIPS results.
Distilling SCALED-D remains to be evaluated. With VVenC, the pseudoinverse
achieves PSNR-based bitrate savings close to those of codec-aware training
and requires no training. Codec awareness still improves SSIM and VMAF with
VVenC.

Training with perceptual objectives through SCALED is a direct extension
of this work, motivated by the differences between PSNR and perceptual
metrics in the benchmark. Other open problems include surrogate-gradient
accuracy, rate proxies for recent codecs, temporal prediction in
codec-aware training, and real-time inference alongside the encoder on a
shared CPU.

\section*{Acknowledgment}
Experiments presented in this paper were carried out using Grid5000, one of the precursor infrastructures of the SLICES-FR testbed, operated by a scientific interest group including 14 major French academic institutes and Universities (see https://slices-fr.eu/).

\bibliographystyle{IEEEtran}
\bibliography{references}

\end{document}